\documentclass[journal=jaaucr,manuscript=article]{achemso}
\SectionNumbersOff
\setkeys{acs}{articletitle=true,keywords=true}

\usepackage[T1]{fontenc}
\usepackage{lmodern}
\usepackage{amsmath,amssymb,bm}
\usepackage{booktabs}
\usepackage{graphicx}
\usepackage{pdfpages}
\usepackage{xcolor}
\usepackage{xurl}
\usepackage{colortbl}
\usepackage[section]{placeins}
\newcommand{\widefigure}[2][170mm]{\makebox[\textwidth][c]{\includegraphics[width=#1]{#2}}}
\usepackage[expansion=false]{microtype}

\graphicspath{{figures/main/}{figures/toc/}}
\colorlet{KOHlight}{blue!14}
\colorlet{KOHdark}{blue!35}
\colorlet{AEMlight}{red!10}
\colorlet{AEMdark}{red!25}
\newcommand*{\OH}{\ensuremath{\mathrm{OH}^{-}}}
\newcommand*{\Kion}{\ensuremath{\mathrm{K}^{+}}}

\title{Rate Is Not Transport: Proton-Transfer Correlations Limit Hydroxide Diffusion under Water Scarcity}

\author{Muhammad Nawaz Qaisrani}
\email{muhammad-nawaz.qaisrani@tu-ilmenau.de}
\author{Jonas H\"anseroth}
\affiliation[TU Ilmenau]{Institute of Physics, Technische Universit\"at Ilmenau, 98693 Ilmenau, Germany}
\author{Mark E. Tuckerman}
\affiliation{Department of Chemistry, New York University, New York, New York 10003, United States}
\alsoaffiliation{Simons Center for Computational Physical Chemistry, New York University, New York, New York 10003, United States}
\author{Christian Dre\ss{}ler}
\affiliation[TU Ilmenau]{Institute of Physics, Technische Universit\"at Ilmenau, 98693 Ilmenau, Germany}


\AtBeginDocument{\setstretch{1.12}}
\DeclareCaptionFont{readable}{\fontsize{9.5}{11}\selectfont}
\begin{document}
\captionsetup[figure]{font={readable,stretch=1}}
\captionsetup[table]{font={readable,stretch=1}}

\begin{abstract}
Hydroxide ions move through water largely by proton transfer, but successive transfers often cancel one another. Such cancellation may matter most where water is scarce, as in concentrated alkaline electrolytes and poorly hydrated anion-exchange membranes (AEMs), where hydroxide diffusion slows sharply. It is unclear how much of this slowdown comes from less frequent transfers and how much from stronger cancellation. We analyze multi-nanosecond simulations with machine-learned interatomic potentials of near first-principles accuracy for aqueous KOH at six concentrations (0.56--17.89~M, 333~K) and an AEM at six hydration levels ($\lambda=5$--50 aqueous oxygens per cationic group, 350~K). We compute the effective correlation factor of structural diffusion, $f_{\mathrm{eff}}$, which equals one for uncorrelated transfers and falls below one when later transfers undo earlier ones. As water content decreases, total hydroxide diffusion falls about 14-fold in both systems. Transfer rates fall by only 24\% in KOH and 8.5\% in the AEM, whereas $f_{\mathrm{eff}}$ decreases by 86\% and 84\%, respectively. Grouping repeated proton exchanges between the same two oxygens into pair residences shows why: as alternative hydrogen-bond partners disappear, the hydroxide moves to a new oxygen pair two to three times less often, and the probability that it returns to the pair it has just left rises from 33\% to 65\% in KOH and from 30\% to 56\% in the AEM. Although $f_{\mathrm{eff}}$ changes six- to sevenfold with water content, the solution and membrane values differ by only 9--25\%. Thus the amount of water, more than what replaces it, controls how far hydroxide moves.
\end{abstract}

\section{Introduction}
\label{sec:introduction}

Proton transfer can move charge through a hydrogen-bonded network much farther than the molecules themselves move, but a single transfer is not necessarily a step forward. In water, both excess protons and hydroxide ions move as molecules carrying the charge diffuse (vehicular diffusion) and as proton transfers shift the charge between molecules (structural diffusion).\cite{Agmon1995,Marx2006,Cukierman2006,Agmon2016} When hydroxide
accepts a proton from neighboring water, that water becomes the new
hydroxide.\cite{Tuckerman1995JCP,Tuckerman2002,Tuckerman2006,Marx2010} Therefore,
two successive transfers can return hydroxide to its original oxygen
($A\rightarrow B\rightarrow A$), a ``rattling'' event that does not contribute
to transport, or carry it to a third one ($A\rightarrow B\rightarrow C$). Even an
onward step need not last: whether it contributes depends on how long the route
back to $A$ survives before hydrogen-bond rearrangements break it.\cite{Chandra2007,Tuckerman2010}
How much proton transfer contributes to diffusion thus depends both on how often
transfers occur and on whether later transfers continue or undo earlier ones.

This distinction matters most where water is scarce: in concentrated alkali
hydroxide solutions and in poorly hydrated anion-exchange membranes (AEMs) for
alkaline electrolyzers and fuel cells.\cite{Chatenet2022,Dekel2018,Henkensmeier2021} The conductivity of aqueous KOH passes
through a maximum and then falls with concentration,\cite{Gilliam2007} while hydroxide conductivity and diffusion in AEMs fall sharply as hydration decreases.\cite{Varcoe2007,Marino2014}
In concentrated electrolytes, fewer waters per ion change hydroxide hydration, ion association and the hydrogen-bond partners available for transfer.\cite{Botti2004,Smiechowski2007,Hellstrom2016,Hellstrom2017,Hellstrom2018}
In AEMs, the positive charges are tethered to a polymer, and lower hydration reshapes the aqueous channels around them.\cite{Zelovich2019,Zelovich2020,Zelovich2021,Zelovich2024,Ouma2022,Dong2018,Zhang2019,Ma2025}

Why hydroxide transport slows in these environments remains unclear. Most explanations focus on the transfer step: the coordination fluctuations, presolvation and hydrogen-bond
reorganization that enable it,\cite{Tuckerman2002,Asthagiri2004,Roberts2009,Marx2010}
a dominant presolvation step that, in NaOH, changes with concentration,\cite{Hellstrom2016}
and, in concentrated solutions, the transfer rate and the rearrangements that limit it.\cite{Hellstrom2016,Gullbrekken2026} In AEM models, ab initio simulations have identified optimal diffusion
pathways and clarified the roles of proton transfer, presolvation and hydroxide
trapping near the cations,\cite{Zelovich2019,Zelovich2020,Zelovich2021,Zelovich2024,Zelovich2022ChemMater}
and in AEM-like nanopores, slower proton transfer and strong attraction between
hydroxide and the fixed cations have been reported.\cite{Long2023} Other proposals include poorly percolating
water domains,\cite{Marino2014} more vehicular motion\cite{Zelovich2021} and
retention near the cations.\cite{Hanseroth2026AEM} Yet fast transfer need not mean
fast transport. In our simulations of 17.89~M KOH, a hydroxide makes about 3,400
transfers per nanosecond, yet 100 consecutive transfers reach on average fewer than
five different oxygens: most transfers return it to an oxygen it has just left.

What follows a transfer has received less attention. Population-correlation
approaches relate solvation states to lifetimes,\cite{Chandra2007,Tuckerman2010} rate theory for the excess proton
separates local exchange from commitment to a new site.\cite{Roy2020} Transfers of the excess proton are often reversed or followed by a change of partner,\cite{Markovitch2008,Berkelbach2009,Tse2015} as also seen for hydroxide,\cite{Hassanali2013} although for the excess proton, sequential hydrogen-bond exchange can prevent rapid return.\cite{Gomez2024} Hydroxide transfers are less correlated in time than those
of hydronium,\cite{Chen2018} but timing alone cannot tell onward moves from
returns. Correlated random walks link reversals to
diffusion.\cite{Bardeen1952,Mehrer2007,HalleKarlstrom1983,Fischer2018,Fischer2019}
For KOH and NaOH, a walk with one back-hop probability, fixed across compositions, has been used to relate self-diffusion to conductivity.\cite{Lagerweij2026} In such a model, any rise in reversal appears as a longer lifetime, whereas lifetimes taken from trajectories depend on how a completed transfer is defined. This model and a recent KOH conductivity analysis\cite{Gullbrekken2026} also assume uncorrelated structural and vehicular motion, although anticorrelation has been
reported for hydroxide in functionalized nanopores.\cite{Long2023} The
correlation factor of hydroxide structural diffusion, which measures how much of
the transfer rate becomes net displacement, has therefore not been measured. It
is also unknown how much of the loss arises within and between exchanging oxygen
pairs, and how both contributions change with water content.

Measuring it is hard: the correlations span many transfers, and the first-principles simulations that established the mechanism\cite{Tuckerman1995JCP,Tuckerman2002,Tuckerman2006,Marx2010} and covered a few KOH and NaOH concentrations\cite{Chen2002JACS,Chen2002JPCB,Zhu2002,Ma2025KOH} are too short for converged diffusion coefficients.\cite{Munoz2022} Machine-learned
interatomic potentials (MLIPs) allow reactive, near-first-principles simulations
over many nanoseconds,\cite{Behler2007,Unke2021,Schran2021,Batzner2022,Batatia2022,Batatia2025Design,Atsango2023,Jinnouchi2023,Lagerweij2025}
yet hydroxide transport has rarely been followed across composition: most MLIP series concern NaOH,\cite{Hellstrom2016,Hellstrom2017,Shao2020} and KOH
studies address transferability and
conductivity.\cite{Hanseroth2025JCP,Lagerweij2025,Gullbrekken2026} AEM simulations have used
idealized pores with tethered
cations\cite{Zelovich2019,Zelovich2020,Zelovich2021,Zelovich2024,Long2023} or
reactive and classical force fields at a few hydration
levels;\cite{Chen2016Voth,Zhang2015,Dong2018,Zhang2019} only recently has an MLIP
covered a realistic AEM across hydration.\cite{Hanseroth2026AEM} No study we know of compares a concentrated electrolyte and a hydrated AEM with the same model type and analysis, although conductivity data within AEM families suggest water content as a common control.\cite{Marino2014,Luo2020}

Here we measure this correlation factor in aqueous KOH at six concentrations
and an AEM at six hydration levels. In three dimensions,
\begin{equation}
D_{\mathrm{str}}=
\frac{\Gamma_{\mathrm{raw}}\left\langle|\mathbf d|^2\right\rangle}{6}
f_{\mathrm{eff}},
\label{eq:intro_correlation}
\end{equation}
where $\Gamma_{\mathrm{raw}}$ is the transfer rate per hydroxide and $\mathbf d$
the displacement of one transfer. The prefactor is what uncorrelated transfers
would give, and $f_{\mathrm{eff}}$ is the ratio of the measured structural
diffusion coefficient to this uncorrelated value. It falls below one when later
transfers undo earlier ones and rises above one when they continue them.
A value of 0.06 means that structural diffusion reaches only 6\% of the
uncorrelated value. Translation of the oxygen that carries the hydroxide (the carrier)
and its covariance with structural motion complete the total,
$D_{\mathrm{tot}}=D_{\mathrm{str}}+D_{\mathrm{veh}}+D_{\mathrm{cross}}$, where
$D_{\mathrm{cross}}$ is negative when translation opposes structural motion. We address self-diffusion only; conductivity also depends on correlations between different ions.\cite{Shao2020,Lagerweij2025,Lagerweij2026}

\begin{figure}[!htbp]
\centering
\widefigure[160mm]{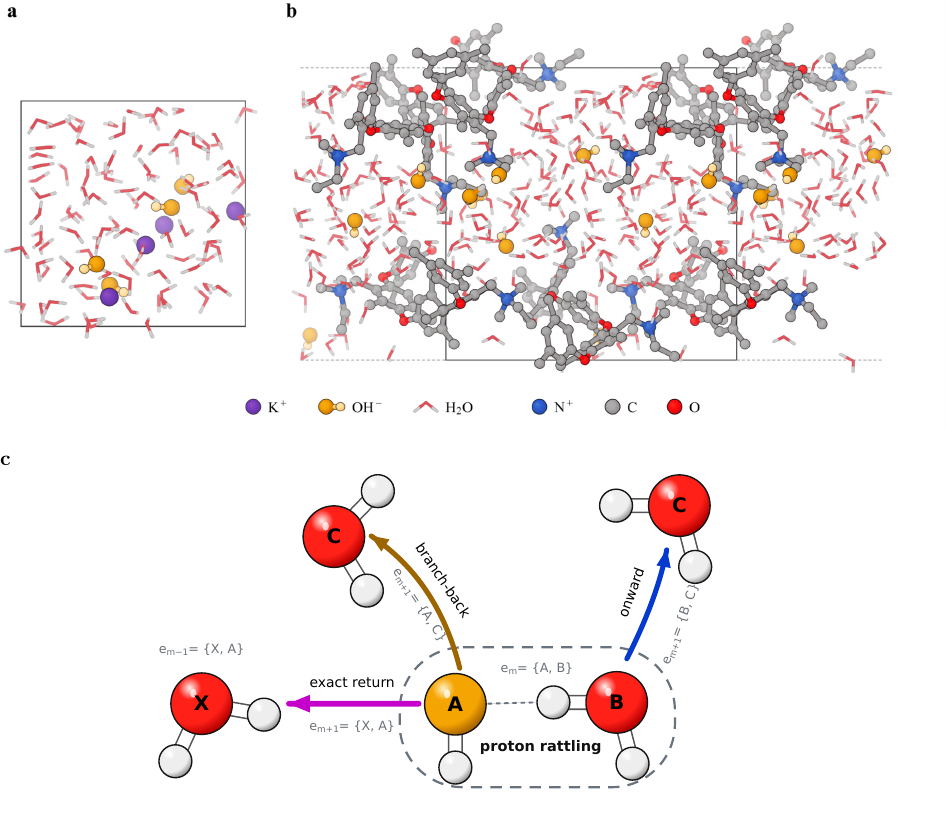}
\caption{\textbf{Systems and pair residences.} \textbf{a}, Aqueous KOH.
\textbf{b}, Hydrated AEM nanochannel (illustrative snapshots; potassium purple,
hydroxide oxygen orange, water red and light gray, cationic nitrogen blue,
polymer carbon and oxygen gray and red). \textbf{c}, Repeated exchange within
the current pair $e_m=\{A,B\}$ (dashed outline) does not change the pair.
Relative to the preceding pair $e_{m-1}=\{X,A\}$, the next pair is $\{B,C\}$ for
onward propagation (blue), $\{A,C\}$ with $C\neq X$ for branch-back (gold), or
$\{X,A\}$ for exact return (magenta). Arrows show hydroxide exits, opposite to
the proton transfer. The residence displacement $\mathbf g_m$ includes the
internal exchanges and the exit; the entry belongs to the preceding residence.}
\label{fig:identity}
\end{figure}

To find where displacement is lost, we group consecutive transfers between the
same two oxygens into a pair residence (residence for short), which ends when a third oxygen joins
(Fig.~\ref{fig:identity}c). Because no transfer is discarded and no minimum lifetime is needed, the correlation factor splits exactly as
$f_{\mathrm{eff}}=f_{\mathrm{intra}}f_{\mathrm{inter}}$. The first measures back-and-forth cancellation within a residence; the second, whether successive
residences add up or cancel as hydroxide moves on or returns.
Comparing them shows which process limits transport and what materials design should address; the residences also show whether translation and structural motion couple within or between pairs. In both systems,
water scarcity barely slows proton transfer but makes it increasingly ineffective
at producing long-range displacement. Hydroxide changes oxygen pairs less often, and the pair it moves to is more
often the one it has just left. The
larger contribution to the decline in the correlation factor comes from
correlations between successive pair residences. Despite the different
environments of concentrated KOH and the polymer membrane, both systems show a
similar dependence of hydroxide transport on water content.

\FloatBarrier

\section{Methods}
\label{sec:methods}

\subsection{Systems and trajectories}

We analyze multi-nanosecond molecular dynamics trajectories generated with MLIPs developed and validated in our
previous work;\cite{Hanseroth2025JCP,Hanseroth2026AEM} no potential was retrained.
The potentials were fine-tuned from MACE-MP-0 foundation models\cite{Batatia2022,Batatia2025Foundation,Hanseroth2026JPCL} against reference calculations with the BLYP functional.\cite{Becke1988,Lee1988}
The KOH series covers six concentrations from 0.56 to 17.89~M at 333~K
(composition-specific potentials, BLYP with D3 dispersion correction\cite{Grimme2010} (BLYP-D3), 7--10~ns per composition). The AEM
model consists of four poly(\textit{p}-phenylene oxide) chains bearing eight
benzyl-dimethylethylammonium groups.\cite{Giovanelli2024,Hanseroth2026AEM} It was
simulated at $\lambda=50$, 20, 15, 12, 10 and 5 at 350~K (BLYP without dispersion
correction, 5--26~ns per hydration level, one channel morphology each). Here $\lambda$
counts aqueous oxygens (water and hydroxide) per cationic site. To place both
series on one axis we use a nominal loading $w$: water molecules per potassium
ion in KOH, and $w=\lambda$ in the AEM. Lower $w$ means less water; because
$\lambda$ also counts hydroxide oxygens, $w$ orders each series but is not
strictly comparable between them. Both series use classical nuclei, a 0.5~fs
time step and coordinates saved every 5~fs. Compositions, potentials and
protocols are given in Supplementary Note~1 and Supplementary Table~S1.

\subsection{Following the hydroxide through pair residences}

At each saved frame, the oxygen carrying the hydroxide is identified by assigning
every hydrogen to its nearest oxygen (Supplementary Note~1). If oxygen $A$
carries it at frame $n-1$ and oxygen $B$ at frame $n$,
\begin{equation}
\delta\mathbf R_{\mathrm{veh}}(n)
=\operatorname{MIC}\!\left[\mathbf r_A(n)-\mathbf r_A(n-1)\right],\qquad
\delta\mathbf R_{\mathrm{str}}(n)
=\operatorname{MIC}\!\left[\mathbf r_B(n)-\mathbf r_A(n)\right],
\label{eq:meth_increments}
\end{equation}
where MIC denotes the minimum-image displacement. The vehicular increment follows
the old carrier $A$ to its position at frame $n$; the structural increment,
nonzero only when $A\neq B$, then moves the hydroxide from there to the new
carrier. The two increments therefore add up to the full displacement of the
hydroxide between the frames,
$\delta\mathbf R_{\mathrm{veh}}(n)+\delta\mathbf R_{\mathrm{str}}(n)=\operatorname{MIC}[\mathbf r_B(n)-\mathbf r_A(n-1)]$,
and no step is counted twice. Their sums give unwrapped coordinates with
$\mathbf R_{\mathrm{tot}}=\mathbf R_{\mathrm{veh}}+\mathbf R_{\mathrm{str}}$.\cite{Tuckerman1995JCP,Marx2010,Fischer2018}
A transfer $j$ contributes $\mathbf d_j=\delta\mathbf R_{\mathrm{str}}(n_j)$; transfers completed
entirely between two saved frames are not resolved.
Every recorded transfer is kept, including rapid reversals; filtering out
short-lived transfers would change the total displacement (Supplementary Note~3).

Consecutive transfers between the same two oxygens (rattling) form a residence, which ends
when a third oxygen joins the sequence. The pair is a transient exchange between
two oxygens, not a stable chemical dimer. With $t_m$ the first frame of residence
$m$, its structural and vehicular displacements are
$\mathbf g_m=\mathbf R_{\mathrm{str}}(t_{m+1})-\mathbf R_{\mathrm{str}}(t_m)$ and
$\mathbf v_m=\mathbf R_{\mathrm{veh}}(t_{m+1})-\mathbf R_{\mathrm{veh}}(t_m)$.
For example, if the carrier visits $X$, $A$, $B$, $A$, $B$, $C$, the transfer
$A\to B$ forms the pair $\{A,B\}$; it ends the preceding residence $\{X,A\}$
and is counted there. Residence $\{A,B\}$ then contains the internal exchanges
$B\to A$ and $A\to B$ and the exit $B\to C$. These two exchanges cancel, so
$\mathbf g_m$ equals the single jump $B\to C$, although three transfers were
recorded. Every transfer belongs to exactly one residence, so residence
displacements add up exactly to the hydroxide displacement. Grouping only labels
which transfers belong together; the hydroxide is still followed on the actual
carrier oxygen (closure checks in Supplementary Note~2).

\subsection{Diffusion coefficients and correlation factors}

For each component $\nu\in\{\mathrm{tot},\mathrm{str},\mathrm{veh}\}$,
\begin{equation}
M_\nu(\tau)
=\left\langle|\mathbf R_\nu(t+\tau)-\mathbf R_\nu(t)|^2\right\rangle
\simeq a_\nu+6D_\nu\tau,
\label{eq:meth_diffusion_fits}
\end{equation}
where the intercept $a_\nu$ absorbs short-time motion, and $D_{\mathrm{cross}}$ is
one third of the fitted slope of
$\langle\Delta\mathbf R_{\mathrm{str}}\cdot\Delta\mathbf R_{\mathrm{veh}}\rangle$.
All components are fitted with the same origins and lags (10--100~ps; KOH fits
over 100--500~ps serve as a check), so that
$D_{\mathrm{tot}}=D_{\mathrm{str}}+D_{\mathrm{veh}}+D_{\mathrm{cross}}$ exactly; a
negative $D_{\mathrm{cross}}$ means that translation opposes structural motion. AEM
displacements are taken only over windows in which the hydroxide stays
continuously in water. Rates are normalized by the total time hydroxide spends in
water: $\Gamma_{\mathrm{raw}}$ counts recorded transfers and $\Gamma_{\mathrm{pair}}$
changes of pair. The mean number of transfers per complete residence, $N_{\mathrm{raw}}$,
is close to $\Gamma_{\mathrm{raw}}/\Gamma_{\mathrm{pair}}$ and equal to it on matched intervals
(Supplementary Note~2).

The mean-squared displacements of one transfer and of one residence,
$C_0=\langle|\mathbf d_j|^2\rangle$ and $G_0=\langle|\mathbf g_m|^2\rangle$, define
the structural diffusion expected if transfers or residences were uncorrelated,
$D_{0,\mathrm{raw}}=\Gamma_{\mathrm{raw}}C_0/6$ and
$D_{0,\mathrm{pair}}=\Gamma_{\mathrm{pair}}G_0/6$. Writing
$D_{\mathrm{str}}/D_{0,\mathrm{raw}}$ as a product gives the exact factorization
\begin{equation}
f_{\mathrm{eff}}=\frac{D_{\mathrm{str}}}{D_{0,\mathrm{raw}}}
=\underbrace{\frac{D_{0,\mathrm{pair}}}{D_{0,\mathrm{raw}}}}_{f_{\mathrm{intra}}}\;
\underbrace{\frac{D_{\mathrm{str}}}{D_{0,\mathrm{pair}}}}_{f_{\mathrm{inter}}} .
\label{eq:meth_factorization}
\end{equation}
The intra-pair factor measures cancellation within residences, and the inter-pair
factor how displacements of different residences reinforce or undo one another;
neither requires residences to be independent. With
$N_{\mathrm{eff}}=G_0/C_0$, the number of uncorrelated transfers that would give
the same mean-squared residence displacement,
$f_{\mathrm{intra}}=N_{\mathrm{eff}}/N_{\mathrm{raw}}$: a residence of ten transfers
that moves the hydroxide as far as two independent transfers has
$f_{\mathrm{intra}}=0.2$. Because
$D_{\mathrm{str}}=D_{0,\mathrm{pair}}f_{\mathrm{inter}}$, the fold decrease of
$D_{\mathrm{str}}$ between two conditions is the product of the fold decreases of
$D_{0,\mathrm{pair}}$ and $f_{\mathrm{inter}}$. Taking logarithms turns this product
into a sum, and we report the share of each term. Recomputing the reference from the fitted windows alone
changes $f_{\mathrm{eff}}$ by less than 0.4\% in all conditions (Supplementary Note~2).

\subsection{Exit pathways and hydrogen-bond alternatives}

For a preceding pair $\{X,A\}$ and current pair $\{A,B\}$, the next pair is
onward $\{B,C\}$, branch-back $\{A,C\}$ with $C\neq X$, or exact return $\{X,A\}$
(Fig.~\ref{fig:identity}c). A water outside the pair is an eligible exit partner
if, just before the exit, it donates a hydrogen bond to the carrier
($r_{\mathrm{OO}}<3.3$~\AA, O--H$\cdots$O angle $\geq130^\circ$). As a reference,
we compute the return probability expected if the hydroxide chose with equal
probability among the eligible partners of the oxygen from which it actually
left; the preceding oxygen $X$ is eligible under the same criteria. Probabilities
are counted over sequences of three residences that lie in the same block and
continuous trajectory, so that the exit type is known. To count the alternatives
to return, we also record how many waters other than $B$ and $X$ donate a hydrogen
bond to $A$ immediately after a pair $\{A,B\}$ forms. These waters would compete
with $X$ if the hydroxide came back to $A$. To test
whether coordination numbers alone control return, we repeat the
analysis for entries in which $B$ accepts exactly three hydrogen bonds from water
and donates at least one, the counts of the presolvated, transfer-ready
configuration in dilute solution.\cite{Tuckerman2002} Details are in Supplementary Note~4.

\subsection{Statistics}

All values are means over non-overlapping 1~ns blocks with block standard errors;
endpoint comparisons carry 95\% intervals (Supplementary
Table~S2). Correlation factors are averaged block by
block, so the separate means of $f_{\mathrm{intra}}$ and $f_{\mathrm{inter}}$ need
not multiply exactly to the mean $f_{\mathrm{eff}}$ (Supplementary Note~6). Analysis and
plotting scripts were written with the help of AI coding assistants (Acknowledgments); the
authors verified them, including the exact displacement-closure checks of Supplementary
Note~2.

\section{Results and Discussion}

In the solution, water surrounds mobile potassium and hydroxide ions; in the
membrane, it fills a channel bounded by polymer chains that carry fixed cationic
groups (Fig.~\ref{fig:identity}a,b). Raising the KOH concentration or lowering the
membrane hydration removes water. Throughout, we follow the hydroxide through the
sequence of pair residences (Fig.~\ref{fig:identity}c). A simpler analysis would ask
where the hydroxide is a fixed time after a transfer; its answer depends on the
chosen time, and it cannot distinguish back-and-forth exchange from net motion
(Supplementary Note~3). An exact return, in contrast, means that the preceding pair
is formed again, and it does not depend on any observation time.

\subsection{Diffusion collapses while proton transfer remains frequent}

\begin{figure}[!htbp]
\centering\widefigure[160mm]{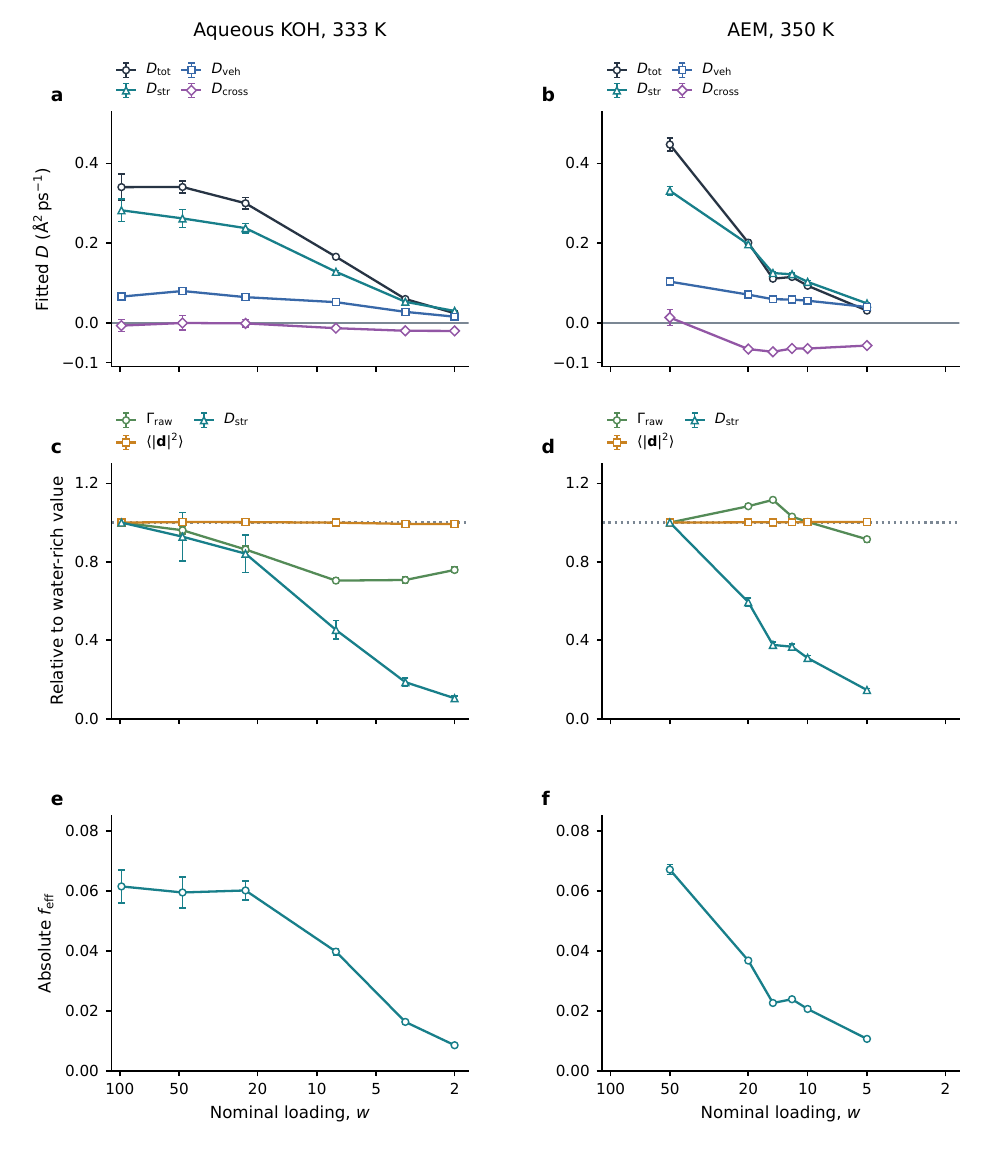}
\caption{\textbf{Diffusion collapses while proton transfer remains frequent.}
Columns compare KOH at 333~K and the AEM at 350~K. \textbf{a,b}, Total,
structural, vehicular and cross diffusion coefficients (10--100~ps fits).
\textbf{c,d}, Transfer rate $\Gamma_{\mathrm{raw}}$, mean-squared jump length $C_0=\langle|\mathbf d|^2\rangle$
and $D_{\mathrm{str}}$, normalized to their water-rich values. \textbf{e,f},
Correlation factor $f_{\mathrm{eff}}$. The loading $w$ decreases along the
logarithmic horizontal axis. Points are means over 1~ns blocks and bars standard
errors, which for normalized quantities include the uncertainty of the
water-rich value (values in Supplementary Tables~S3
and S4). AEM coefficients use only windows in which the
hydroxide stays in water.}
\label{fig:transport}
\end{figure}

Water scarcity slows hydroxide diffusion about 14-fold, while the transfer
rate falls only modestly (Fig.~\ref{fig:transport} and Table~\ref{tab:comparison}).
Between the water-rich and water-poor endpoints, $D_{\mathrm{tot}}$ falls 14.3-fold
in KOH and 14.7-fold in the AEM, and structural diffusion 9.6- and 6.8-fold
(95\% intervals in Supplementary Table~S2). The transfer rate, however, falls by only 24\%
in KOH and 8.5\% in the AEM, and the mean-squared displacement per transfer
changes by less than 1\% (Fig.~\ref{fig:transport}c,d); the AEM rate is
non-monotonic at intermediate hydrations. Neither the number of transfers nor
their length explains the decline. What changes is how many new oxygens the
transfers reach: within 100 consecutive transfers, a hydroxide visits about 12
distinct oxygens in dilute KOH and 13 at $\lambda=50$, but only about 5 at the
water-poor end of both series (Supplementary Fig.~S10).

The correlation factor explains it. It measures how much of the structural
diffusion expected from independent transfers is actually realized
(Eq.~\ref{eq:intro_correlation}). In KOH, $f_{\mathrm{eff}}$ decreases from 0.0615 to
0.00855 (Fig.~\ref{fig:transport}e), by 86\% (95\% interval 83--89\%); in the AEM,
from 0.0671 to 0.0107 (Fig.~\ref{fig:transport}f), by 84\% (83--85\%). Even in
dilute KOH, structural diffusion reaches only 6\% of the uncorrelated value, and
less than 1\% at the highest concentration. Cancellation between transfers is
strong when water is plentiful and becomes much stronger when it is scarce. Most of
the decrease in structural diffusion therefore comes from these correlations, not
from slower transfer. Vehicular diffusion also decreases, but it must be read
together with the cross term. At both water-poor endpoints, the negative cross term
outweighs the vehicular contribution, so carrier translation reduces total
diffusion
(Fig.~\ref{fig:transport}a,b), for reasons we return to below.

\FloatBarrier

\subsection{The loss lies between pairs}

Two changes in the sequence of transfers turn frequent exchange into little net
motion: the hydroxide moves on to a new oxygen less often, and successive
displacements increasingly oppose one another. The pair reference
$D_{0,\mathrm{pair}}$ separates the two through
$f_{\mathrm{eff}}=f_{\mathrm{intra}}f_{\mathrm{inter}}$
(Eq.~\ref{eq:meth_factorization}). The product holds by construction; what is
informative is how differently the two factors change with water content.

\begin{figure}[!htbp]
\centering\widefigure[168mm]{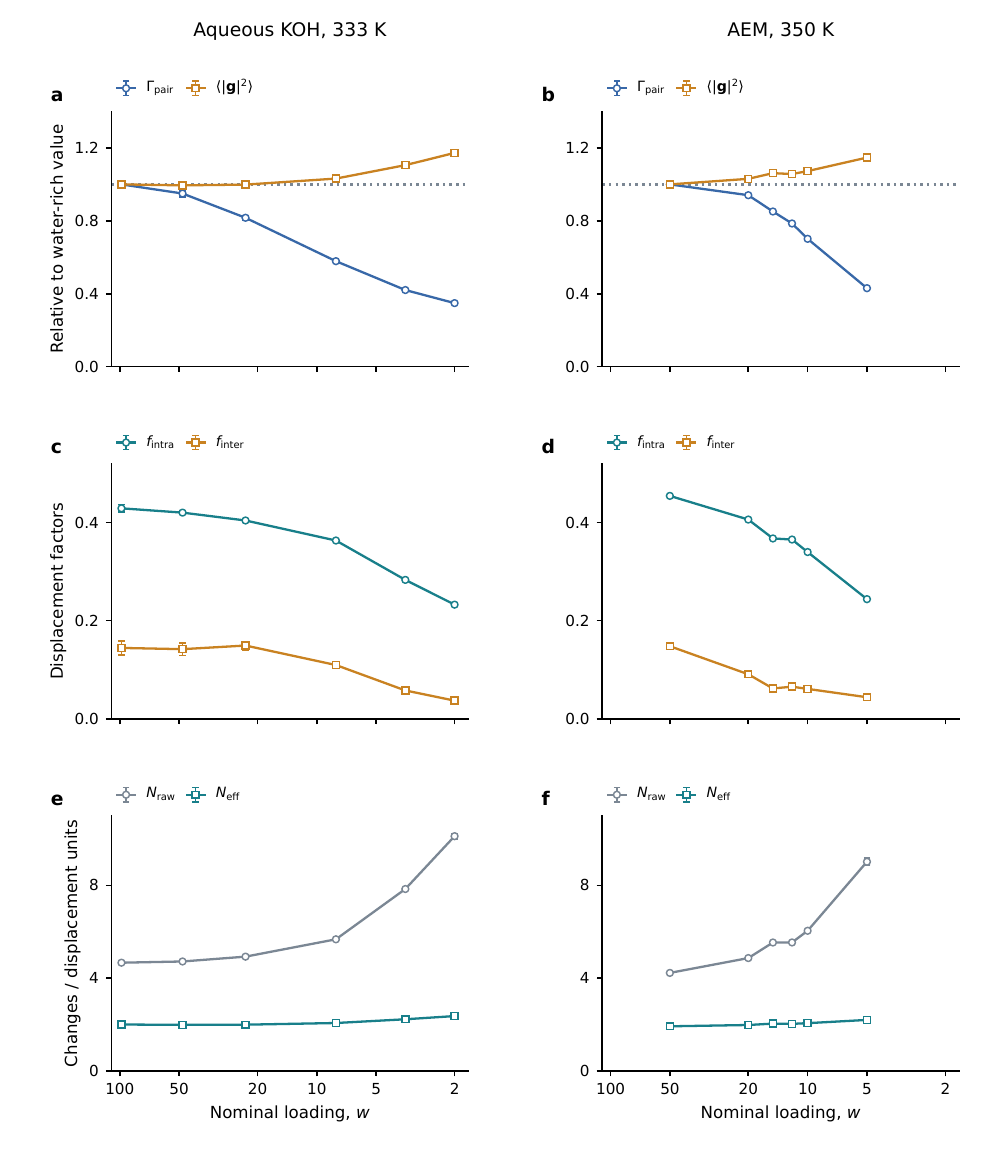}
\caption{\textbf{Fewer pair changes and more cancellation.} \textbf{a,b},
Pair-change rate $\Gamma_{\mathrm{pair}}$ and mean-squared residence displacement
$G_0$, normalized to their water-rich values. \textbf{c,d}, Intra-pair factor
$f_{\mathrm{intra}}$ and inter-pair factor $f_{\mathrm{inter}}$. \textbf{e,f},
Transfers per residence, $N_{\mathrm{raw}}$, and $N_{\mathrm{eff}}=G_0/C_0$, with
$G_0=\langle|\mathbf g|^2\rangle$. Columns compare KOH and the AEM. Block means and
standard errors; factors are computed in each block before averaging ($f_{\mathrm{intra}}$
and $f_{\mathrm{inter}}$ in Supplementary Table~S4b; endpoint residence
statistics in Supplementary Table~S4c).}
\label{fig:cancellation}
\end{figure}

The hydroxide changes pair less often as water becomes scarce
(Fig.~\ref{fig:cancellation}a,b): $\Gamma_{\mathrm{pair}}$ falls from 0.97 to
0.34~ps$^{-1}$ in KOH (2.9-fold) and 2.3-fold in the AEM, while the mean-squared
residence displacement $G_0$ increases slightly, by 15--17\% in both. The loss at the
residence level therefore comes from fewer changes of pair, not from shorter
displacements. The exit jump itself
stays close to 6~\AA$^2$; the small increase of $G_0$ comes from internal exchange
(Supplementary Note~4).

Within a residence, additional transfers add little displacement. In KOH the
mean residence lasts about three times longer at 17.89~M than at 0.56~M, and the
number of transfers per residence, $N_{\mathrm{raw}}$, rises from 4.7 to 10.1, yet
$N_{\mathrm{eff}}$ changes only from 2.0 to 2.4 (Fig.~\ref{fig:cancellation}e).
The AEM behaves in the same way (Fig.~\ref{fig:cancellation}f; all values in
Supplementary Table~S4c). At 5~fs
resolution, 76--90\% of recorded transfers are back-and-forth exchange within a
pair ($1-1/N_{\mathrm{raw}}$; Supplementary Table~S4c and
Fig.~S3), as expected for a proton shared between two closely spaced
oxygens\cite{Tuckerman2002,Roberts2009} and for protons in short hydrogen bonds
generally.\cite{Qaisrani2025JPCL} Consequently $f_{\mathrm{intra}}$ almost halves
in both systems, from 0.43 to 0.23 in KOH (Table~\ref{tab:comparison}).

Cancellation between residences removes more. In KOH, $f_{\mathrm{inter}}$ falls
3.9-fold, while the pair reference $D_{0,\mathrm{pair}}$ falls 2.45-fold; together
they give the 9.6-fold decrease of structural diffusion ($2.45\times3.92=9.6$).
Because logarithms turn this product into a sum, we can say that 60\% of the
decrease comes from the inter-pair factor and 40\% from the pair reference, which combines the slower
pair-change rate with the slightly larger residence displacement (Supplementary
Note~6). In the AEM, the inter-pair share is 63\%. These shares describe how a measured
decrease divides between two factors; they are not independent causes. Counted
per recorded transfer instead, the slower transfer rate accounts for only 12\%
(KOH) and 5\% (AEM) of the decrease in structural diffusion.

\FloatBarrier

\subsection{The hydroxide increasingly returns to the pair it has just left}

\begin{figure}[!htbp]
\centering\widefigure[168mm]{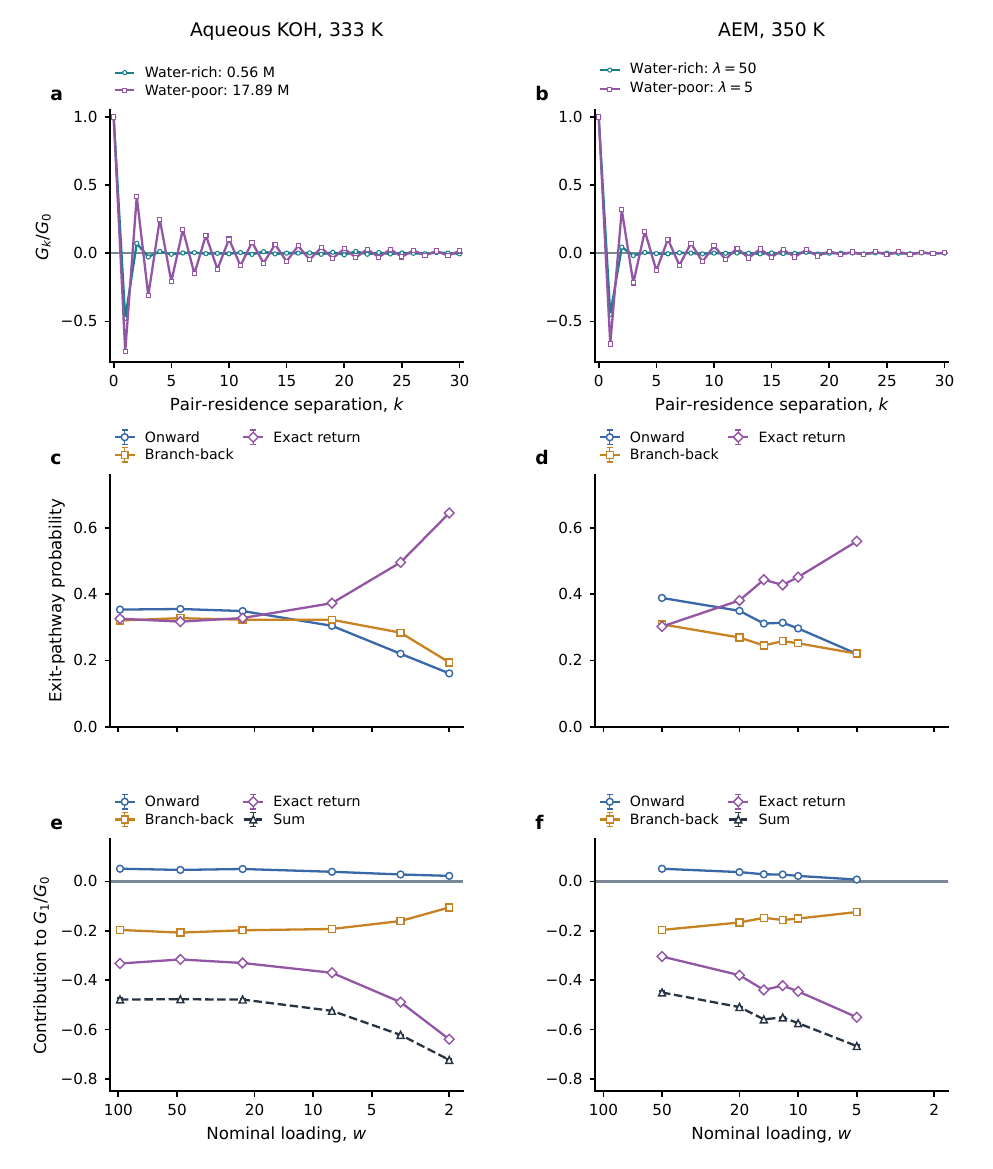}
\caption{\textbf{Return to the preceding pair strengthens reversal.} Columns
compare KOH and the AEM. \textbf{a,b}, Residence correlations $G_k/G_0$ at the
endpoints; shading shows one block standard error; $k$ counts residences.
\textbf{c,d}, Exit-pathway probabilities. \textbf{e,f}, Pathway-weighted
contributions to $G_1^{\mathrm{classified}}/G_0$ (Eq.~\ref{eq:pathwaycorrelation});
dashed curves show their sum. Each product $\mathbf g_{m-1}\cdot\mathbf g_m$ is
assigned to the exit pathway of residence $m$.}
\label{fig:pathways}
\end{figure}

To see how residences undo each other, we compute the correlation between
residence displacements $k$ residences apart,
\begin{equation}
G_k=\langle\mathbf g_m\cdot\mathbf g_{m+k}\rangle,\qquad
f_{\mathrm{inter}}^{\infty}=1+2\sum_{k=1}^{\infty}\frac{G_k}{G_0},
\label{eq:paircorrelation}
\end{equation}
where $k$ counts residences, not time, and $\infty$ marks the long-time limit
(Supplementary Note~2). Positive $G_k$ means that displacements $k$ residences
apart reinforce each other, negative $G_k$ that they oppose each other. We show
the measured correlations up to $k=30$ but do not assume that their finite sum
equals the fitted $f_{\mathrm{inter}}$. In both systems the negative correlation between
adjacent residences becomes stronger as water is removed and is followed by
alternating positive and negative values (Fig.~\ref{fig:pathways}a,b). A change of
pair therefore does not erase the memory of earlier motion.

Return to the preceding pair explains much of this. Its probability rises from
0.33 to 0.65 in KOH and from 0.30 to 0.56 in the AEM (Fig.~\ref{fig:pathways}c,d),
and a returning residence points almost exactly opposite to the one before it
(mean cosine about $-0.9$; Supplementary Note~4), so more frequent return cancels
more displacement although jump lengths barely change. To separate how often each pathway occurs from how
much it cancels, we split the adjacent correlation by exit type $\alpha$ (onward,
branch-back or exact return),
\begin{equation}
G_1^{\mathrm{classified}}=
\sum_{\alpha}P_{\alpha}
\left\langle\mathbf g_{m-1}\cdot\mathbf g_m\mid\alpha_m=\alpha\right\rangle,
\label{eq:pathwaycorrelation}
\end{equation}
with $P_\alpha$ the probability of each exit; the conditional average contains both
the lengths and the relative direction of the two displacements.
$G_1^{\mathrm{classified}}/G_0$
changes from $-0.48$ to $-0.72$ in KOH and from $-0.45$ to $-0.67$ in the AEM
(Fig.~\ref{fig:pathways}e,f). The exact-return contribution dominates this change;
the branch-back contribution becomes less negative and the positive onward
contribution shrinks. In the AEM, onward exits also reinforce the preceding
displacement less as water is removed, whereas in KOH they do not (Supplementary Note~4). Correlations beyond adjacent residences also contribute to the full
$f_{\mathrm{inter}}$.

\FloatBarrier

\subsection{Return rises as alternative water partners disappear}

\begin{figure}[!htbp]
\centering\widefigure[170mm]{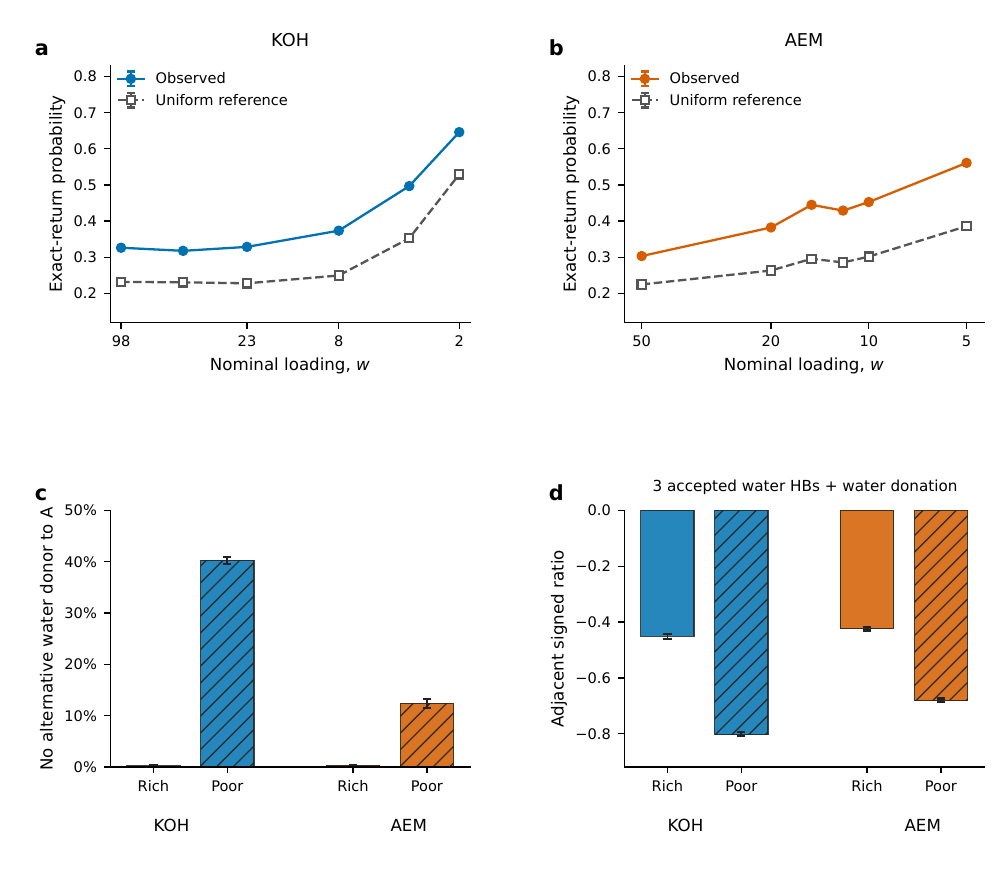}
\caption{\textbf{Fewer water connections and stronger reversal.} \textbf{a,b},
Observed probability of exact return in KOH and the AEM, and the probability
expected for uniform choice among the eligible water partners of the oxygen from
which the hydroxide actually left. \textbf{c}, Fraction of pair entries with no
alternative water donor to $A$ (excluding the current pair and $X$).
\textbf{d}, Adjacent signed ratio $R_{1,s}$, the sum of
$\mathbf g_m\cdot\mathbf g_{m+1}$ divided by the sum of $|\mathbf g_m|^2$ over
entries in which $B$ accepts three hydrogen bonds from water and donates at least
one (Supplementary Note~4); $-0.45$ means that the next residence undoes 45\% of
the displacement. In c,d, solid and hatched bars mark water-rich and water-poor
endpoints. Bars are block standard errors.}
\label{fig:mechanism}
\end{figure}

More return could reflect fewer alternatives, a stronger preference for the
preceding oxygen, or both. We therefore compare the observed return with the
uniform-choice reference (Methods); an eligible partner is found for more than
99.6\% of exits. In KOH the reference rises from 0.23 to 0.53 while the observed
return rises from 0.33 to 0.65, and the mean number of candidate waters falls from
2.7 to 1.7 (Fig.~\ref{fig:mechanism}a). The reference rise accounts for 93\% of the
observed rise: most of the extra return follows from the loss of alternatives. In
the membrane, the reference rises from 0.22 to 0.39 against an observed 0.30 to
0.56 (Fig.~\ref{fig:mechanism}b), and accounts for only 63\% of the rise. The
excess of observed over reference return grows by 0.02 in KOH but by 0.10 in the
AEM (intervals in Supplementary Note~4): the membrane develops an additional
preference for return. Its origin is not resolved here: the reference
tells us how much return is expected from the number of available partners, not
why the membrane shows more. Retention near the fixed
cations\cite{Hanseroth2026AEM} is one candidate; the higher temperature and the
reference without dispersion correction could also contribute.

The water connections at pair entry show the same loss of competition. The
preceding oxygen $X$ still donates a hydrogen bond to $A$ in 93--96\% of endpoint
residences (Supplementary Note~4), but the fraction of entries with no alternative water donor to $A$
rises from 0.24\% to 40\% in KOH and from 0.33\% to 12\% in the AEM
(Fig.~\ref{fig:mechanism}c). The route back remains; the routes onward disappear.

Hydroxide coordination falls as well. At the water-rich endpoints, a hydroxide accepts
on average 4.09 (KOH) and 4.02 (AEM) hydrogen bonds from water, consistent with the
hypercoordinated resting state that the presolvation picture describes for
water-rich conditions;\cite{Tuckerman2002,Marx2010} at the water-poor endpoints it accepts 2.96 and 3.42
(Supplementary Fig.~S5a). The presolvation
principle still holds at low water content, but because the coordination numbers
differ, so do the conditions for coordination matching.\cite{Zelovich2019,Marx2010} Ab initio simulations of KOH
likewise find that coordination falls while the transfer barrier stays
similar.\cite{Ma2025KOH} Coordination alone does not decide return, however. Among entries in which $B$ has the coordination of the
presolvated configuration in water-rich conditions, return still increases, from 0.35 to 0.49 in KOH and
from 0.33 to 0.54 in the AEM (Supplementary Fig.~S5b and
Table~S6b), and the next residence undoes more of the
displacement (Fig.~\ref{fig:mechanism}d). This test fixes the number of hydrogen
bonds, not their geometry; the results are consistent with a slower
reorganization of the network around the pair, also reflected in the 4.3- and
2.6-fold decreases of vehicular diffusion. Water scarcity barely slows the
elementary transfer; it removes the partners to which the hydroxide could move on,
so leaving the current pair becomes the limiting step.

\FloatBarrier

\subsection{Carrier translation turns against structural motion}
\label{sec:coupling}

Translation of the carrier oxygen reinforces structural motion within a pair but
opposes it across pairs, and water scarcity removes mainly the reinforcing part.
The cross term is close to zero in dilute KOH and at $\lambda=50$, but negative at
low water content (Fig.~\ref{fig:transport}a,b). Splitting it by residence
(Supplementary Note~5 and Supplementary Fig.~S6) shows a positive
same-residence part and a negative delayed part. Before a transfer the carrier
moves toward its partner, so translation and the next jump point the same way;
a later return requires the new carrier to move back, which opposes the earlier
jump. Because vehicular motion is recorded only for the oxygen that currently
carries the hydroxide, such opposing translation enters the covariance only when
the hydroxide revisits an oxygen; consistently, internal exchange and exact return
contribute negatively at both water-poor endpoints (Supplementary Note~5). As water
is removed, both parts shrink, but the positive one six- to sevenfold and the
negative one only fourfold in KOH and twofold in the AEM (values in Supplementary
Table~S7): reinforcement weakens faster than opposition, so the net cross
term turns negative. At 17.89~M KOH, this makes total diffusion smaller
than structural diffusion alone. This may help explain a recent conductivity analysis
that assumed independent vehicular and proton-transfer motion and found that the
proton-transfer contribution vanishes near 18~M.\cite{Gullbrekken2026} This interpretation applies to our definition, in which
vehicular motion follows the carrier oxygen; another split of the same total
would redistribute the covariance but leave $D_{\mathrm{tot}}$ unchanged.

\subsection{Water content as a common control}

Both systems lose transport by the same route (Table~\ref{tab:comparison}): the
transfer rate falls only modestly, the hydroxide changes pair less often, and
returns to the preceding pair become more common. $f_{\mathrm{intra}}$ decreases
by similar factors in KOH and the AEM (1.84 and 1.86), $f_{\mathrm{inter}}$ about
twice as much (3.92 and 3.38). The magnitudes agree as well. At the water-rich
end, the three correlation factors differ between the two systems by at most 9\%,
and the return probability by 0.02; at the water-poor end by at most 25\%, and
by 0.08. Between the two ends,
the same quantities change two- to sevenfold. Water is displaced by dissolved
\Kion{} and \OH{} in one system and by a polymer with tethered ammonium groups in
the other, yet the effect of water content is several times larger than the
difference between them. This is consistent with water content acting, to first
order, as a common control on hydroxide mobility, as conductivity measurements
within AEM families indicate,\cite{Marino2014,Luo2020} and identifies the
cancellation of successive transfers as a microscopic origin of it.

The comparison has limits: one electrolyte and one membrane chemistry, a loading
$w$ defined differently in the two systems, different temperatures and
electronic-structure references, and water-poor endpoints that are not matched in
local hydration (40\% of entries without an alternative donor in KOH, 12\% in the
AEM). The two systems also differ in how the terms combine: in KOH the larger
decrease of structural diffusion dominates, whereas in the AEM a smaller
structural decrease is reinforced by a more negative cross term ($-0.057$ against
$-0.021$~\AA$^2$\,ps$^{-1}$). Like the extra preference for return, these
differences cannot be assigned to confinement alone.

\textit{Robustness.} The trends do not depend on the analysis choices we tested
(Supplementary Note~6). $f_{\mathrm{eff}}$ differs by less than 4\% between 0.56,
1.13 and 2.32~M KOH, although the two most dilute cells contain only one and two
hydroxide ions. Fits over 100--500~ps instead of 10--100~ps give 14.0- instead of
14.3-fold decreases of $D_{\mathrm{tot}}$ and 8.3- instead of 9.6-fold decreases of
$D_{\mathrm{str}}$ in KOH, with the inter-pair factor still carrying most of the
latter. Taking $\lambda=20$ instead of the less sampled $\lambda=50$ as the
water-rich AEM reference preserves the direction of every change. Return still
increases when short residences are excluded, and residence sums reproduce the
fitted cross coefficient within its uncertainty at the water-rich and within 10\%
at the water-poor ends. Exact magnitudes depend on the fitting window: at 17.89~M
the mean-squared displacement is not yet fully linear within 500~ps.

\begin{table}[!htbp]
\caption{\textbf{Shared transport losses and different contributions in KOH and
the AEM.} Endpoints are 0.56 and 17.89~M KOH at 333~K, and $\lambda=50$ and 5 in
the AEM at 350~K. Block means from 10--100~ps fits. Uncertainties and the other
conditions are given in Supplementary
Tables~S3--S6; $\Gamma_{\mathrm{pair}}$ is
tabulated there for the endpoints and shown for all conditions in Fig.~\ref{fig:cancellation}a,b.}
\label{tab:comparison}
\centering\small
\begin{tabular}{l>{\columncolor{KOHlight}}r>{\columncolor{KOHlight}}r%
                 >{\columncolor{AEMlight}}r>{\columncolor{AEMlight}}r}
\toprule
 & \multicolumn{2}{c}{\cellcolor{KOHdark}KOH}
 & \multicolumn{2}{c}{\cellcolor{AEMdark}AEM}\\
Quantity & water-rich & water-poor & water-rich & water-poor\\\midrule
$\Gamma_{\mathrm{raw}}$ (ps$^{-1}$)
  & 4.527 & 3.433 & 4.888 & 4.472\\
$\Gamma_{\mathrm{pair}}$ (ps$^{-1}$)
  & 0.970 & 0.338 & 1.155 & 0.497\\
$f_{\mathrm{intra}}$
  & 0.429 & 0.233 & 0.454 & 0.244\\
$f_{\mathrm{inter}}$
  & 0.144 & 0.0368 & 0.148 & 0.0438\\
$f_{\mathrm{eff}}$
  & 0.0615 & 0.00855 & 0.0671 & 0.0107\\
$P_{\mathrm{obs}}$ (exact return)
  & 0.326 & 0.646 & 0.303 & 0.561\\
$D_{\mathrm{str}}$ (\AA$^2$\,ps$^{-1}$)
  & 0.282 & 0.0294 & 0.331 & 0.0484\\
$D_{\mathrm{veh}}$ (\AA$^2$\,ps$^{-1}$)
  & 0.0655 & 0.0151 & 0.103 & 0.0394\\
$D_{\mathrm{cross}}$ (\AA$^2$\,ps$^{-1}$)
  & $-0.0073$ & $-0.0207$ & $0.013$ & $-0.0574$\\
$D_{\mathrm{tot}}$ (\AA$^2$\,ps$^{-1}$)
  & 0.340 & 0.0238 & 0.447 & 0.0303\\
\bottomrule
\end{tabular}
\end{table}
\FloatBarrier

\section{Conclusions}

Hydroxide diffusion depends on how often protons are transferred and on whether
successive transfers carry the ion onward or back. In aqueous KOH and in a
hydrated AEM, total diffusion falls about 14-fold from water-rich to
water-poor conditions, while the transfer rate falls by only 24\% and 8.5\%. The
correlation factor of structural diffusion falls by about 85\% in both: proton
transfer remains frequent but becomes largely unproductive. Grouping the transfers
into pair residences shows where displacement is lost. Most of the loss lies
between pairs: $f_{\mathrm{inter}}$ falls about twice as much as
$f_{\mathrm{intra}}$. The hydroxide changes pair two to three times less often and
returns more often to the pair it has just left. The reason is that the alternative
partners disappear while the route back remains; this accounts for almost all of the
rise in return in KOH and for 63\% of it in the membrane. Return also rises among
hydroxides with the water-rich presolvated coordination, so counting hydrogen
bonds is not enough to predict it. Carrier translation supports structural motion
within a pair but opposes it between pairs; at low water content the supporting
part is largely lost, and total diffusion falls below structural diffusion
alone.

The correlation factors of the solution and the membrane agree within 9--25\%,
whereas they change six- to sevenfold with water content. To first order, the
amount of water, more than what replaces it, controls how far hydroxide moves. The
two systems differ in two respects: hydroxide in the membrane returns more often
than the number of available partners explains, and its carrier translation
opposes structural motion more strongly.

For the design of hydroxide conductors, the factorization points to where the loss
sits. The slower transfer rate explains only 12\% of the decrease of structural
diffusion in KOH and 5\% in the AEM; the rest is carried mainly by
$f_{\mathrm{inter}}$. A hydroxide conductor therefore needs two properties: an
environment in which protons can be transferred, and a hydrogen-bond network that
offers a way onward after each transfer. The first can be present without the
second, so keeping water domains connected at low hydration may matter more than
the local transfer rate. In the membrane studied here, return
exceeds what the number of partners predicts, so partner availability alone is
not a sufficient criterion.

Measuring $f_{\mathrm{eff}}$ required following hydroxide over many transfers, at
many compositions and in a realistic membrane, which machine-learned interatomic
potentials made feasible. The residence correlations also show that a change of pair does not erase the
memory of earlier motion: displacements several residences apart remain
correlated. How far this memory reaches, and whether a model simple enough to predict
transport beyond the time scales of molecular dynamics can capture it, are open
questions. For lithium in silicon anodes, Markov state models
built on machine-learned dynamics already bridge atomistic and mesoscale
transport.\cite{Qaisrani2026JCTC} Absolute coefficients carry the usual finite-size
and electronic-structure
uncertainties,\cite{Lin2012,Munoz2022,YehHummer2004,Celebi2021} and nuclear quantum
effects are not included; extensions to other cations, polymers, morphologies and
quantum nuclei are under way. Because the analysis requires only the sequence of
transfer events and their displacements, it can be applied to other proton
conductors, such as hydrated acidic membranes, to ask how much of their proton
transfer is productive.

\begin{suppinfo}
Simulation systems, AEM proton deficits, carrier assignment and limitations
(Note~1); displacement closure, correlation-factor derivations and matched-window
reference check (Note~2); alternative event definitions and distinct oxygens visited
per window of transfers (Note~3); return pathways, hydrogen-bond reference and
coordination classes (Note~4); structural--vehicular covariance by residence
(Note~5); uncertainty estimates and robustness checks (Note~6); Tables S1--S7 and
Figures S1--S10 (PDF).
\end{suppinfo}

\section*{Acknowledgments}

We acknowledge funding from the Th\"uringer Aufbaubank (TAB) and the European
Social Fund Plus (ESF+) within the project KapMemLyse (Grant Nos.\ 2024 FGR 0081 and
2024 FGR 0082). ChatGPT (OpenAI; GPT-5 series models) and Claude (Anthropic; Claude 5
series models) were used between July and December 2026 to edit the language, to prepare the LaTeX source, and to help write
analysis and plotting scripts; all figures were generated by these scripts from the
simulation data. The authors reviewed
and tested all AI-assisted code, edited all text, and take full responsibility for the
content of this article.

\section*{Competing Interests}
The authors declare no competing financial interest.

\section*{Data Availability}
The molecular dynamics trajectories analyzed here were generated in our previous
studies,\cite{Hanseroth2025JCP,Hanseroth2026AEM} which describe their simulation
protocols; raw trajectories are available from the authors of those studies under the
conditions described there. Source data for all figures and tables and the analysis and
plotting code are publicly available at
\url{https://github.com/NawazQaisrani/hydroxide-rate-not-transport}; the
transfer-event records needed to recompute the analysis are available from the
corresponding author and will be archived on Zenodo.

\section*{Author Contributions}
M.N.Q. conceived the study, performed the analysis and wrote the manuscript. J.H.
developed the interatomic potentials and performed the molecular dynamics simulations.
C.D. supervised the project and acquired funding. All authors discussed the results,
revised the manuscript and approved its final version.

\begingroup
\setstretch{1}\small
\bibliography{references}
\endgroup

\clearpage


\section*{Supplementary material}

# Supporting Information

## Rate Is Not Transport: Proton-Transfer Correlations Limit Hydroxide Diffusion under Water Scarcity


Muhammad Nawaz Qaisrani[1], Jonas Hänseroth[1],
Mark E. Tuckerman[2,3] and Christian Dreßler[1]

[1]Institute of Physics, Technische Universität Ilmenau,
98693 Ilmenau, Germany

[2]Department of Chemistry, New York University,
New York, New York 10003, United States

[3]Simons Center for Computational Physical Chemistry,
New York University, New York, New York 10003, United States

Correspondence: muhammad-nawaz.qaisrani@tu-ilmenau.de


## Contents



This document supports the analysis of hydroxide transport in aqueous KOH and in an anion-exchange membrane (AEM) simulated with machine-learned interatomic potentials (MLIPs). Note 1 describes the simulation details, how the hydroxide is followed and the limitations common to all analyses. Note 2 proves that grouping transfers into pair residences preserves displacement exactly and derives the correlation factors (main Eqs. 1 and 4). Note 3 explains why simpler event definitions are not used and counts the distinct oxygens a hydroxide visits. Note 4 supports the return and hydrogen-bond results (main Figs. 4 and 5), Note 5 the structural–vehicular coupling (Fig. S6), and Note 6 the uncertainty estimates and the robustness checks summarized in the main text. Tables S3 and S4 list the main quantities for all twelve conditions.

**Notation.** The symbols used most often are listed here; each is defined where it first appears.

$\Gamma_{\text{raw}}$**,** $C_0$ Recorded proton transfers per hydroxide per picosecond spent in water, and the mean-squared displacement of one transfer.

$D_{\text{tot}}$**,** $D_{\text{str}}$**,** $D_{\text{veh}}$**,** $D_{\text{cross}}$ Total, structural, vehicular and cross diffusion coefficients, with $D_{\text{tot}} = D_{\text{str}} + D_{\text{veh}} + D_{\text{cross}}$.

$D_{0,\text{raw}}$ Structural diffusion expected for uncorrelated transfers, $\Gamma_{\text{raw}} C_0/6$.

$f_{\text{eff}}$ Correlation factor $D_{\text{str}}/D_{0,\text{raw}}$: one for uncorrelated transfers, below one when later transfers undo earlier ones.

**Residence** $m$**,** $\mathbf{g}_m$**,** $\mathbf{v}_m$ A run of transfers between the same two oxygens, and its structural and vehicular displacements.

$\Gamma_{\text{pair}}$**,** $G_0$**,** $D_{0,\text{pair}}$ Rate of changes of oxygen pair, mean-squared residence displacement, and $\Gamma_{\text{pair}} G_0/6$.

$f_{\text{intra}}$**,** $f_{\text{inter}}$ Cancellation within residences ($D_{0,\text{pair}}/D_{0,\text{raw}}$) and correlation between residences ($D_{\text{str}}/D_{0,\text{pair}}$); $f_{\text{eff}} = f_{\text{intra}} f_{\text{inter}}$.

$N_{\text{raw}}$**,** $N_{\text{eff}}$ Mean number of transfers per residence, and $G_0/C_0$; $f_{\text{intra}} = N_{\text{eff}}/N_{\text{raw}}$.

$G_k$**,** $H_k$ Correlation of structural displacements, and of structural with vehicular displacements, for residences $k$ apart.

$\Gamma_{\text{ret}}$ Rate of retained residences, those whose exit class is known (Note 5).

$f_{\text{match}}$**,** $\rho_{\text{ref}}$ Correlation factor and reference ratio from the matched-window check (Note 2).

# Supplementary Note 1: systems, trajectories and carrier assignment

## Simulation systems and potentials

The potentials and trajectories were developed and validated in our previous work; no potential was retrained for the present analysis.[1–3] Table S1 lists the compositions and sampling. Both series use classical nuclei, a 0.5 fs integration step and coordinates saved every 5 fs. Transfers completed entirely between saved frames are unresolved.

For aqueous KOH, composition-specific models were fine-tuned from the MACE-MP-0 foundation model using 2,000 configurations per composition computed with the Becke–Lee–Yang–Parr (BLYP) functional[4;5] and D3 dispersion correction[6] (BLYP-D3).[1;7;8] CP2K/Quickstep reference calculations used DZVP-MOLOPT-GTH basis sets[9] and Goedecker–Teter–Hutter (GTH) pseudopotentials.[10;11] Reported force root-mean-square errors were 29.3–35.1 meV $\text{Å}^{-1}$; validation also examined O–H and O–O radial distributions, species mean-squared displacements and distance-dependent transfer probabilities. Canonical production used Langevin dynamics in the Atomic Simulation Environment (ASE) at 333 K.[12] The present records span 7.26–10.22 ns, extending beyond the 3 ns production reported in the parent study. Cubic cell lengths span approximately 13.24–14.41 Å; minimum-image operations use each frame’s cell matrix. Each hydroxide ion is a defect of one missing proton; we use “defect” and “hydroxide” interchangeably in this document. The number of hydroxide defects equals the number of KOH formula units (Table S1a).

The AEM model follows the reported FAA-3 ionomer chemistry: four five-monomer poly(*p*-phenylene oxide) chains with benzyl-dimethylethylammonium groups at 40% functionalization, giving eight fixed cations.[3;13] Each chain is bonded to its own periodic image across the cell boundary, so the backbones are effectively infinite and have no chain ends. MACE-MP-0-small was fine-tuned against 2,500 BLYP configurations of a 296-atom subsystem, without a dispersion correction. Reference calculations used CP2K, GTH pseudopotentials and DZVP-MOLOPT basis sets. The validation force error was 26 meV $\text{Å}^{-1}$; independent full-channel errors were 116 and 97 meV $\text{Å}^{-1}$ at nominal hydration $\lambda = 3$ and 10 (aqueous oxygens per fixed cation; see below), and radial distributions were also compared. After geometry optimization and 10 ns of isothermal–isobaric equilibration, canonical dynamics used a three-link Nosé–Hoover chain[14] with a 50 fs coupling time. We analyze six hydration levels at 350 K, with 5.16–25.84 ns per condition. Full model-development details are given in our previous study.[3]

## AEM loading and proton deficits

The reference polymer contains 484 atoms and eight fixed cationic groups. The hydration label obeys $N_{\mathrm{O,aq}} = 8\lambda$, where $N_{\mathrm{O,aq}}$ counts aqueous oxygen sites, including hydroxide carriers. The total atom count is

$$N_{\mathrm{atoms}} = 484 + 3N_{\mathrm{O,aq}} - 8, \tag{S1}$$

where the subtraction of eight accounts for the eight missing protons relative to fully protonated polymer and water. This deficit can be distributed between the aqueous and polymer regions. The label $\lambda$ therefore counts all aqueous oxygen sites per fixed cation, not neutral waters alone; the instantaneous number of two-hydrogen waters is $N_{\mathrm{O,aq}} - n_{\mathrm{aq}}(t)$, where $n_{\mathrm{aq}}(t)$ is the number of aqueous defects. Rare other coordination states are recorded by the assignment diagnostics.

We denote the non-aqueous part of the proton deficit by $n_{\mathrm{mem}}$; it counts missing protons assigned outside the aqueous pool, not intact hydroxides bound to the polymer. Initial $n_{\mathrm{mem}}$ values are 3, 1, 0, 1, 1 and 2 for $\lambda = 50$, 20, 15, 12, 10 and 5 (Table S1b), corresponding to reference polymer C–H counts of 253, 255, 256, 255, 255 and 254 out of 256. At $\lambda = 50$, most of the mean membrane deficit of 3.048 is therefore already present initially, and these populations cannot be interpreted as equilibrium

hydration-dependent binding. At $\lambda = 10$, one hydrogen labeled as polymer-origin is initially attached to an aqueous oxygen; its original polymer bonding site is not established.

## Carrier assignment and continuity

For KOH, each hydrogen is assigned to its nearest oxygen using minimum-image distances. An oxygen with one assigned hydrogen is a candidate hydroxide carrier; an oxygen with two is water. If nearest-oxygen counting does not recover the prescribed defect count, oxygens are ranked using

$$h_i = 2 - \sum_{H} \frac{1}{1 + \exp[(r_{iH} - r_0)/a]}, \qquad r_0 = 1.25\ \text{Å}, \quad a = 0.05\ \text{Å}, \tag{S2}$$

where $r_{iH}$ is the minimum-image O–H distance and $r_0$ and $a$ set the center and width of the switching function. The prescribed number of oxygens with largest $h_i$ are selected; this ranking is needed in fewer than $10^{-3}$ of frames. The score maintains the carrier count; it is not an atomic charge or a solvation-state assignment. Simultaneous carrier changes are matched by minimizing the total squared minimum-image distance between disappearing and appearing sites.

For AEM hydrogen assignment, the candidates are all oxygen atoms and, for a polymer hydrogen bonded to carbon in the first frame, that reference carbon. Each hydrogen is assigned to the nearest candidate. Reference C–H bonds are identified in the first frame with a 1.35 Å cutoff. C–H and O–H thresholds of 1.35 and 1.30 Å flag stretched bonds and configurations with more than one nearby parent atom; the nearest-parent assignment is retained even when they are exceeded. Aqueous oxygens with one assigned hydrogen identify hydroxide carriers. The non-aqueous deficit is $n_{\text{mem}} = 256 - N_{\text{H,poly}}$, where $N_{\text{H,poly}}$ counts hydrogens assigned to polymer atoms; the aqueous and non-aqueous deficits sum to eight, which is checked at every frame. Capture, inactivity, identity reassignment or a trajectory discontinuity ends a continuous aqueous interval. Rates include all aqueous exposure, including intervals with no exchange.

## Scope and limitations

The following limitations apply to all analyses in this document and are stated once here. (i) Nuclei are classical. Nuclear quantum effects, known to influence hydroxide solvation and transfer,[15] are not included; their effect on $f_{\text{eff}}$, its residence-level factors and the structural, vehicular and cross contributions is under investigation. (ii) Absolute coefficients depend on the electronic-structure approximation, the potentials, cell size and sampling.[16–19] No hydrodynamic finite-size correction is applied; such a correction would be expected to act mainly on molecular translation, and separate corrections to the structural, vehicular and cross contributions would need to preserve their sum. (iii) Diffusion coefficients are finite-window estimates (primary window 10–100 ps); asymptotic linear growth is not established at the most concentrated KOH conditions (Note 6). (iv) The AEM simulations sample one equilibrated channel morphology per hydration and omit the commercial composite’s poly(ether ether ketone) phase, chain-length dispersity and macroscopic tortuosity. AEM displacement statistics are conditional on continuously aqueous intervals. (v) The KOH and AEM series differ in temperature, electronic-structure settings and confinement; trends within each series are more robust than cross-system comparisons of absolute magnitudes. (vi) The dilute KOH conditions contain one or two hydroxide defects, so their statistics derive from one or two defect trajectories. (vii) Numerical closure checks (Notes 2 and 6) establish internal consistency of the analysis, not potential accuracy or long-time convergence.[20] (viii) Uncertainties are block standard errors or block-resampling intervals. They assume approximately independent 1 ns blocks[21] and include neither systematic model errors nor variation between membrane morphologies.

# Supplementary Note 2: displacement preservation and correlation factors

## Raw transfers and the independent-transfer reference

The total, structural and vehicular coordinates follow main Eq. 2: vehicular motion follows the oxygen carrying the defect at the start of each saved-frame interval, and a change of carrier adds a structural increment at its end. All recorded reversals are retained. For structural transfer vectors $\mathbf{d}_j$, define $C_k = \langle \mathbf{d}_j \cdot \mathbf{d}_{j+k} \rangle$, where $j$ indexes transfers and $k$ their separation. With stationary event statistics,

$$\left\langle \left| \sum_{j=1}^{N} \mathbf{d}_j \right|^2 \right\rangle = NC_0 + 2\sum_{k=1}^{N-1} (N-k)C_k, \tag{S3}$$

where $N$ is the number of transfers and $C_0 = \langle |\mathbf{d}|^2 \rangle$. For zero drift, a stable rate $\Gamma_{\mathrm{raw}}$ and a convergent correlation sum, division by $6t$ gives

$$D_{\mathrm{str}} = \frac{\Gamma_{\mathrm{raw}}}{6} \left( C_0 + 2\sum_{k=1}^{\infty} C_k \right). \tag{S4}$$

Omitting the terms with $k \geq 1$ defines $D_{0,\mathrm{raw}} = \Gamma_{\mathrm{raw}} C_0/6$, which is exact for uncorrelated transfers; these need not be fully independent. The measured ratio is $f_{\mathrm{eff}} = D_{\mathrm{str}}/D_{0,\mathrm{raw}}$ (Table S4b). Equation S4 counts transfers, not elapsed time, so it is not compared term by term with the 10–100 ps fits; the measured raw-transfer correlations are discussed in Note 3.

## Pair residences

A maximal consecutive run of transfers involving the same unordered oxygen pair defines a residence (main Fig. 1). The boundary $t_m$ is immediately after entry. The complete structural vector $\mathbf{g}_m$ includes internal exchanges after entry and the terminal exit; entry belongs to the preceding complete interval. The corresponding vehicular vector is $\mathbf{v}_m$. Summing the underlying increments gives

$$\sum_{m=p}^{q-1} \mathbf{g}_m = \mathbf{R}_{\mathrm{str}}(t_q) - \mathbf{R}_{\mathrm{str}}(t_p), \tag{S5}$$

with the same identity for vehicular and total displacement. Pair grouping partitions the original motion between matched boundaries and introduces no midpoint coordinate.

Across the six KOH compositions, maximum reconstruction differences are below $5.7 \times 10^{-14}$ Å for total displacement and $8.3 \times 10^{-13}$ Å for pair vectors. The stored AEM coordinates use single precision, so the AEM tolerance accounts for rounding at the two interval endpoints; all twelve conditions pass the reconstruction and factorization checks. Original-coordinate and pair-boundary fits use different finite sets of time origins and need not coincide exactly (Fig. S1a); their largest total-diffusion difference is $0.0168\ \text{Å}^2\,\mathrm{ps}^{-1}$ at 0.56 M (4.9%).

Writing $G_0 = \langle |\mathbf{g}|^2 \rangle$ and $D_{0,\mathrm{pair}} = \Gamma_{\mathrm{pair}} G_0/6$, insertion of the pair reference gives

$$f_{\mathrm{eff}} = \underbrace{\frac{D_{0,\mathrm{pair}}}{D_{0,\mathrm{raw}}}}_{f_{\mathrm{intra}}} \underbrace{\frac{D_{\mathrm{str}}}{D_{0,\mathrm{pair}}}}_{f_{\mathrm{inter}}}. \tag{S6}$$

This factorization requires shared inputs, not independent or Markovian residences. On matched complete intervals, $\Gamma_{\mathrm{raw}}/\Gamma_{\mathrm{pair}} = N_{\mathrm{raw}}$ and $N_{\mathrm{eff}} = G_0/C_0$, so $f_{\mathrm{intra}} = N_{\mathrm{eff}}/N_{\mathrm{raw}}$ (Table S4a). The rate

relation requires the same interval boundaries for both counts. A transfer crossing a block boundary is kept in the event catalog but omitted when coordinates are restarted in each block; this changes rates by less than 0.002%. The pair-vector expansion follows Eq. S3 with $N$ and $C_k$ replaced by the residence count $M$ and $G_k = \langle \mathbf{g}_m \cdot \mathbf{g}_{m+k} \rangle$, with the same convergence requirements in its stationary limit.

## Transfer rates and conditional AEM transport

Transfer rates are normalized by the time that hydroxide ions spend in water,

$$\mathcal{E}_{\mathrm{aq}} = \int n_{\mathrm{aq}}(t)\,\mathrm{d}t, \qquad \Gamma_{\mathrm{raw}} = \frac{N_{\mathrm{tr}}}{\mathcal{E}_{\mathrm{aq}}}, \qquad \Gamma_{\mathrm{pair}} = \frac{N_{\mathrm{res}}}{\mathcal{E}_{\mathrm{aq}}}, \tag{S7}$$

where $n_{\mathrm{aq}}(t)$ is the number of aqueous defects, $N_{\mathrm{tr}}$ the number of recorded transfers and $N_{\mathrm{res}}$ the number of complete residences. In KOH, where every hydroxide is always in water, $\mathcal{E}_{\mathrm{aq}} = N_{\mathrm{OH}} T_{\mathrm{obs}}$, with $T_{\mathrm{obs}}$ the analyzed duration. In the AEM, $\mathcal{E}_{\mathrm{aq}}$ also includes short stays in water that are too brief to enter the diffusion windows defined below.

Let $I_a(t, \tau) = 1$ when defect label $a$ remains continuously aqueous over $[t, t + \tau]$, and zero otherwise. For component $\nu \in \{\mathrm{tot}, \mathrm{str}, \mathrm{veh}\}$, the conditional mean square is

$$M_{\nu}^{\mathrm{aq}}(\tau) = \frac{\sum_{a,t} I_a(t, \tau) |\Delta \mathbf{R}_{\nu,a}(t, \tau)|^2}{\sum_{a,t} I_a(t, \tau)}. \tag{S8}$$

The same indicator weights the structural–vehicular covariance, preserving the total-displacement expansion on that sample. Rates, however, use all aqueous exposure. To test whether this difference in weighting affects the factors, we form the matched independent-transfer self term

$$Q^{\mathrm{aq}}(\tau) = \frac{\sum_{a,t} I_a(t, \tau) \sum_{j \in (a,t,t+\tau]} |\mathbf{d}_j|^2}{\sum_{a,t} I_a(t, \tau)}, \tag{S9}$$

so that the remaining mutual term is

$$M_{\mathrm{str}}^{\mathrm{aq}} - Q^{\mathrm{aq}} = \frac{2 \sum_{a,t} I_a(t, \tau) \sum_{i<j \in (a,t,t+\tau]} \mathbf{d}_i \cdot \mathbf{d}_j}{\sum_{a,t} I_a(t, \tau)}. \tag{S10}$$

The inner sums include transfers of defect $a$ after $t$ and at or before $t+\tau$. Fitting $Q^{\mathrm{aq}}(\tau) \simeq a_Q + 6 D_{0,\mathrm{match}} \tau$ with the same lag points, origins and ordinary least squares as the structural mean square defines $f_{\mathrm{match}} = D_{\mathrm{str}}/D_{0,\mathrm{match}}$ and $\rho_{\mathrm{ref}} = D_{0,\mathrm{match}}/D_{0,\mathrm{raw}}$, with $f_{\mathrm{eff}} = f_{\mathrm{match}} \rho_{\mathrm{ref}}$ within each block. KOH uses the same construction without the aqueous indicator. Origins and lag points are those of the primary diffusion fits (Note 6). Across all twelve conditions, mean $\rho_{\mathrm{ref}}$ lies within 0.4% of unity (Table S4b), so reference weighting does not account for the decrease in the correlation factors. The main text uses the exposure-based factors; this check only tests them.

# Supplementary Note 3: alternative event definitions

We compare pair residences with three simpler descriptions: the raw transfer sequence, persistence-filtered events and the defect position after a fixed time.

## Raw-transfer correlations

Figure S3 shows the signed raw-transfer correlations $C_k/C_0$ and the partial sums $F_K = 1 + 2\sum_{k=1}^{K} C_k/C_0$. Successive transfers alternate strongly between reversal and reinforcement, so partial sums oscillate with $K$. The adjacent-cutoff mean $F_K^{\mathrm{adj}} = (F_{K-1} + F_K)/2$ damps the alternating final contribution but is not an average over all partial sums; the exact finite-$N$ expression weights $C_k/C_0$ by $1 - k/N$ (Eq. S3). Neither operation establishes infinite-lag convergence or maps transfer index onto elapsed time. Grouping transfers into pair residences absorbs the dominant within-pair alternation into $\mathbf{g}_m$, leaving the between-pair correlations analyzed in the main text.

## Persistence filtering

Requiring a minimum persistence time before a carrier change is counted alters the recorded sequence (Fig. S1b–d). From 0 to 500 fs persistence, the concentrated/dilute rate ratio changes from 0.758 to 0.303, while the corresponding correlation-factor ratio rises from approximately 0.139 to 0.391. The filtered structural diffusion at 500 fs differs by $+4.6\%$ and $-26.2\%$ from the unfiltered dilute and concentrated values. Filtering therefore redistributes the rate–correlation decomposition according to an arbitrary threshold and does not preserve displacement, whereas pair grouping retains every recorded transfer and preserves displacement exactly between matched boundaries.

## Fixed-time endpoint classification

For an initiating transfer $A \to B$ at $t_j$, a single-oxygen classifier inspects the carrier at $t_j + \tau$; the endpoint is $A$, $B$ or outside $\{A, B\}$ (Fig. S2). The scan covers all six KOH compositions at 0.2, 0.5, 1 and 2 ps. The fractions vary with $\tau$ while the concentration trends persist: return and retention increase and the outside-pair probability decreases. These probabilities describe the endpoint oxygen, not a unique pathway, because several intervening exchanges can lead to the same endpoint, and their values depend on the chosen observation time. A pair residence instead ends when a third oxygen enters the recorded transfer sequence, without a chosen time. Neither construction resolves sub-frame transfers.

## Distinct oxygens per window of transfers

A direct count shows the same loss without any model. We divide the transfer sequence of each hydroxide into consecutive windows of $K$ transfers, inside one complete 1 ns block and, in the AEM, one continuously aqueous interval, and count the distinct oxygens that carry the hydroxide in each window, including its starting oxygen. All recorded transfers are included. For $K = 100$, the count falls from 12.2 at 0.56 M to 4.6 at 17.89 M KOH and from 13.5 at $\lambda = 50$ to 5.3 at $\lambda = 5$ (Fig. S10), while $\Gamma_{\mathrm{raw}}$ falls by only 24% and 8.5% (Table S4a). Absolute counts depend on $K$, because revisits accumulate with window length: the fraction of transfers that reach a new oxygen falls from 19% to 10% in KOH and from 20% to 11% in the AEM for $K = 20$, and from 9.6% to 2.4% and from 11% to 3.0% for $K = 200$. We count per window of transfers rather than per unit time because a hydroxide in the most dilute cell visits nearly all 99 oxygens of the box within 1 ns. The count describes revisiting; it does not separate exchange within a pair from return between pairs, which the pair residences do.

# Supplementary Note 4: return pathways and molecular connections

## Exit pathways

Exit classes are defined in the main-text Methods (main Fig. 1); the onward oxygen $C$ in $\{B, C\}$ may be the preceding oxygen $X$. These classes are mutually exclusive for a classifiable triple, that is, three consecutive residences whose preceding and following pairs are both known, and each probability is the number of exits in a class divided by the number of such triples. Because of this requirement, the sample is slightly smaller than the one used for the correlation functions. The exit label belongs to the later residence in the adjacent product $\mathbf{g}_{m-1} \cdot \mathbf{g}_m$ (main Eq. 6). Dot products retain both displacement magnitude and direction, whereas conditional cosines describe direction alone; zero-length vectors enter dot-product means but not cosine means. Exact-return vectors are nearly antiparallel: endpoint mean cosines change from $-0.906$ to $-0.946$ in KOH and from $-0.891$ to $-0.916$ in the AEM.

Pathway contributions depend on the displacement conditional on each exit as well as its probability. The mean adjacent dot product conditional on onward exit changes from $1.753 \pm 0.079$ to $1.956 \pm 0.063$ $\text{Å}^2$ in KOH, but from $1.530 \pm 0.029$ to $0.443 \pm 0.077$ $\text{Å}^2$ in the AEM. An onward identity change therefore need not provide the same reinforcement in different environments.

## Hydrogen-bond availability reference

The reference retains the observed exit side and selects uniformly among outside-pair waters donating a hydrogen bond to the instantaneous carrier. Water denotes an aqueous oxygen with two assigned hydrogens; eligibility requires $r_{\mathrm{OO}} < 3.3$ Å and a donor O–H–O angle of at least $130^\circ$. For candidate set $\mathcal{S}_i$ at exit $i$,

$$p_i^{\mathrm{ref}} = \mathbf{1}(\text{exit through } A)\frac{\mathbf{1}(X \in \mathcal{S}_i)}{|\mathcal{S}_i|}. \tag{S11}$$

Here $\mathbf{1}$ is one when its argument is true and zero otherwise, and $|\mathcal{S}_i|$ is the number of eligible waters; an exit through $B$ cannot recover $\{X, A\}$. An exit enters the comparison only when its candidate set is nonempty and contains the observed destination; observed and reference probabilities are evaluated on this same set before block averaging. We average $p_i^{\mathrm{ref}}$ over exits rather than using the reciprocal of the mean candidate count. Coverage exceeds 99.6% for all conditions (Table S6a). Among eligible exits through $A$, the mean candidate count decreases from 2.714 to 1.717 in KOH and from 2.633 to 2.068 in the AEM. Figure S4 shows the KOH residence-duration controls and the observed and reference probabilities.

The observed-minus-reference gap is formed within each block. Using 20,000 independent block resamples within each endpoint, with observed and reference estimates paired in each resampled block (NumPy generator seed 20261028), the poor-minus-rich increase is 0.0221 (95% percentile interval 0.0136–0.0308) in KOH and 0.0964 (0.0899–0.1030) in the AEM. Because the reference retains the observed exit side, it is not a complete stochastic model of pathway selection and does not identify candidate number as a unique cause of return.

## Water connections and coordination classes

Hydrogen bonds use the criteria above and count distinct donor–acceptor oxygen pairs; accepted and donated counts refer only to neutral water. The equilibrium count sample uses probes spaced by four saved frames (20 fs); pretransfer counts are measured immediately before recorded transfers. These are different ensembles from the pair-entry statistics.

Entry geometry is measured immediately after the entry transfer, when the carrier is $B$. Eligible donors to $A$ exclude $A$ and $B$; alternatives also exclude $X$. Because $A$ is ordinarily neutral water at this instant, this is a connectivity diagnostic for return through $A$, not a count of transfers currently available to a hydroxide at $A$. Fractions use all valid complete-residence entries, including blocks with zero occurrences of a state. At entry, the preceding oxygen $X$ donates a hydrogen bond to $A$ in 96.5% and 92.7% of residences at the KOH endpoints and in 95.5% and 95.7% at the AEM endpoints.

Class $s$ requires that entry carrier $B$ accept exactly three hydrogen bonds from neutral water and donate at least one to neutral water. It does not impose donor planarity, hydroxide O–H orientation or a complete solvation geometry; an oxygen with no donated bond to water may still donate to another hydroxide or a polymer oxygen. For class origins $\mathcal{O}_s$ and the subset $\mathcal{V}_s$ with a valid successor in the same continuous sequence, define

$$R_{1,s} = \frac{\sum_{m \in \mathcal{V}_s} \mathbf{g}_m \cdot \mathbf{g}_{m+1}}{\sum_{m \in \mathcal{O}_s} |\mathbf{g}_m|^2}. \tag{S12}$$

The successor need not belong to class $s$, and the denominator includes all class origins. Unlike a mean cosine, which normalizes each vector pair separately, $R_{1,s}$ measures adjacent cancellation for the selected entries; it is formed in each block and is not a long-time correlation factor.

## Residence displacement scale

Writing $\mathbf{g}_m = \mathbf{a}_m + \mathbf{q}_m$, where $\mathbf{a}_m$ contains internal exchange and $\mathbf{q}_m$ is the terminal exit,

$$G_0 = \langle |\mathbf{a}_m|^2 \rangle + \langle |\mathbf{q}_m|^2 \rangle + 2 \langle \mathbf{a}_m \cdot \mathbf{q}_m \rangle. \tag{S13}$$

The terminal mean square changes only from 6.041 to 6.008 $\text{Å}^2$ in KOH and from 6.037 to 6.048 $\text{Å}^2$ in the AEM; the internal and mixed terms account for nearly all of the increase in $G_0$ (Fig. S5d).

## Interpretive limits

The coordination comparison is motivated by established hydroxide solvation mechanisms[15;22–24] but does not test every structural feature of those mechanisms. Residence-age profiles condition on survival to that age and are not continuous hydrogen-bond lifetimes or renewal rates. Cation-contact populations alone do not establish cation blocking, because the concentrated KOH sample lacks a comparable population of unassociated candidate waters. We therefore report fewer choices and stronger reversal without attributing the remaining return preference to orientation, ion association or network renewal alone.

# Supplementary Note 5: structural–vehicular covariance

Using the residence displacements $\mathbf{g}_m$ and $\mathbf{v}_m$ (main-text Methods), we separate the covariance of structural and vehicular displacement within the same residence, $H_0$, from that between residences $k$ apart, $H_k$, which contains both time orders:

$$H_0 = \langle \mathbf{v}_m \cdot \mathbf{g}_m \rangle, \qquad H_k = \langle \mathbf{v}_m \cdot \mathbf{g}_{m+k} \rangle + \langle \mathbf{g}_m \cdot \mathbf{v}_{m+k} \rangle, \quad k \geq 1. \tag{S14}$$

Their finite sum,

$$D_{\text{cross}}^{(K)} = \frac{\Gamma_{\text{ret}}}{3} \left[ H_0 + \sum_{k=1}^{K} H_k \right], \tag{S15}$$

with $\Gamma_{\text{ret}}$ the rate of residences whose exit class is known (Eq. S18), is evaluated up to $K = 30$ (up to $K = 200$ in the KOH convergence check). We call it the residence sum and use it only to show which residences contribute to the covariance; the reported cross coefficient is always the one fitted to the mean-squared displacements (main Eq. 3).

The same-residence contribution is positive and the delayed contribution negative (Fig. S6). Before a transfer, the carrier moves toward its partner, so its translation and the following jump point the same way. After the jump, a return requires the new carrier to move back toward the oxygen it came from, and this translation opposes the earlier jump. Because vehicular motion is recorded only for the current carrier, such opposing translation enters the covariance only when the hydroxide revisits an oxygen. Consistent with this picture, internal exchange and exact return contribute negatively at both water-poor endpoints (Fig. S8, Table S7b). Both contributions shrink as water becomes scarce, but the positive one shrinks faster (six- to sevenfold, against four- and twofold for the delayed term in KOH and the AEM), so the net cross term turns negative.

Over $M$ stationary consecutive residences,

$$\left\langle \left( \sum_m \mathbf{g}_m \right) \cdot \left( \sum_n \mathbf{v}_n \right) \right\rangle = M H_0 + \sum_{k=1}^{M-1} (M-k) H_k. \tag{S16}$$

The same-residence term enters once; both time orders enter at positive separation. Division by $3t$ gives the stationary long-time cross relation when the sum converges. Endpoint same-residence and delayed contributions are listed in Table S7a. Finite sums through $K = 200$ in KOH and $K = 30$ in the AEM are compared with the fitted cross coefficients in Fig. S7; the two estimators weight observations differently, and AEM residence sums also require classifiable sequences.

To separate internal exchange from the terminal exit, write $\mathbf{g}_m = \mathbf{a}_m + \mathbf{q}_m$ as in Note 4. If $\alpha_m$ labels that exit, define $\mathbf{g}_m^{\text{internal}} = \mathbf{a}_m$ and $\mathbf{g}_m^{\alpha} = \mathbf{1}(\alpha_m = \alpha)\mathbf{q}_m$. For channel $\beta$ (internal, onward, branch-back or exact return), linearity gives

$$\begin{aligned} D_{\text{cross},\beta}^{(K)} = {} & \frac{\Gamma_{\text{ret}}}{3} \bigg[ \langle \mathbf{v}_m \cdot \mathbf{g}_m^{\beta} \rangle \\ & + \sum_{k=1}^{K} \left\{ \langle \mathbf{v}_m \cdot \mathbf{g}_{m+k}^{\beta} \rangle + \langle \mathbf{g}_m^{\beta} \cdot \mathbf{v}_{m+k} \rangle \right\} \bigg]. \end{aligned} \tag{S17}$$

In both time orders, the exit label is attached to the residence contributing the structural vector. All four contributions use the same classifiable sequences, so their sum gives the finite cross estimate. An internal channel can be negative despite positive same-residence covariance because it also contains delayed terms (Fig. S8; Table S7b).

For the AEM, both residences in a correlation pair must lie in the same complete block and uninterrupted aqueous defect trajectory, and a residence with an unknown exit class breaks the sequence. If a continuous sequence $r$ contains $M_r$ residences, the number of available pairs at separation $k$ and the rate of retained residences are

$$N_k = \sum_r \max(M_r - k, 0), \qquad \Gamma_{\text{ret}} = \Gamma_{\text{pair}} \frac{N_{\text{classified}}}{N_{\text{all}}}, \tag{S18}$$

where $N_{\text{classified}}$ counts complete residences with a known exit class and $N_{\text{all}}$ counts all complete residences.

# Supplementary Note 6: uncertainties and robustness checks

## Block averaging

For $n_{\mathrm{blk}}$ non-overlapping 1 ns block estimates $z_b$,

$$\overline{z} = \frac{1}{n_{\mathrm{blk}}} \sum_b z_b, \qquad s(\overline{z}) = \sqrt{\frac{\sum_b (z_b - \overline{z})^2}{n_{\mathrm{blk}}(n_{\mathrm{blk}} - 1)}}. \tag{S19}$$

There are 7–10 usable blocks per KOH condition and 5–25 per AEM condition. AEM reblocking averages existing 1 ns estimates in longer groups rather than refitting longer windows (Table S5b); at $\lambda = 50$, two 2 ns groups use only four of five blocks and one 5 ns group cannot estimate uncertainty.

Factors are averaged as blockwise ratios. For shared block inputs,

$$\overline{f_{\mathrm{eff}}} = \overline{f_{\mathrm{intra}}}\,\overline{f_{\mathrm{inter}}} + \frac{1}{n_{\mathrm{blk}}} \sum_b (f_{\mathrm{intra},b} - \overline{f_{\mathrm{intra}}})(f_{\mathrm{inter},b} - \overline{f_{\mathrm{inter}}}), \tag{S20}$$

where the last term is the covariance of the two factors across blocks; this is why their separate means need not multiply to the mean effective factor. For a ratio $R = \overline{z}/\overline{z}_{\mathrm{ref}}$ between independently sampled conditions, first-order propagation gives

$$s_R^2 = \frac{s_z^2}{\overline{z}_{\mathrm{ref}}^2} + \frac{\overline{z}^2 s_{\mathrm{ref}}^2}{\overline{z}_{\mathrm{ref}}^4}, \tag{S21}$$

where $s_z$ and $s_{\mathrm{ref}}$ are block standard errors. A shared reference correlates normalized points; a reference divided by itself is one with zero uncertainty.

## Uncertainty in endpoint comparisons

Fold decreases use ratios of condition means, $R = \overline{z}_{\mathrm{rich}}/\overline{z}_{\mathrm{poor}}$; percentage decreases use $100(1 - 1/R)$ (Table S2). KOH intervals are calculated from the archived unrounded means, standard errors and block counts using the log-delta Student-$t$ approximation. With $u_r = (s_r/\overline{z}_r)^2$ and $u_p = (s_p/\overline{z}_p)^2$ for rich ($r$) and poor ($p$) endpoints, the standard error of $\ln R$ is $\sqrt{u_r + u_p}$, the Welch degrees of freedom are $\nu = (u_r + u_p)^2/[u_r^2/(n_r - 1) + u_p^2/(n_p - 1)]$, and the interval is $\exp[\ln R \pm t_{0.975,\nu}\sqrt{u_r + u_p}]$, where $n$ is the block count. This approximation assumes independent endpoint samples and stable positive means.

For the AEM, complete 1 ns block vectors are resampled with replacement, independently within each endpoint, using 100,000 resamples (NumPy generator seed 20261029); all quantities from a block are kept together, and the 2.5th and 97.5th percentiles of the recomputed comparisons are reported. The same method is applied to the matched-window fits of Note 2 (footnote to Table S2). Resampling five blocks at $\lambda = 50$ cannot compensate for a single sampled channel morphology.

## Logarithmic endpoint comparison

For endpoint block means, define $\widetilde{f}_{\mathrm{inter}} = \overline{D}_{\mathrm{str}}/\overline{D}_{0,\mathrm{pair}}$, where the tilde distinguishes this ratio of means from the mean of blockwise ratios. Then

$$\ln \frac{\overline{D}_{\mathrm{str}}^{\mathrm{rich}}}{\overline{D}_{\mathrm{str}}^{\mathrm{poor}}} = \ln \frac{\overline{D}_{0,\mathrm{pair}}^{\mathrm{rich}}}{\overline{D}_{0,\mathrm{pair}}^{\mathrm{poor}}} + \ln \frac{\widetilde{f}_{\mathrm{inter}}^{\mathrm{rich}}}{\widetilde{f}_{\mathrm{inter}}^{\mathrm{poor}}}, \tag{S22}$$

and dividing either term by the left-hand side gives its logarithmic share. In the primary KOH fits, the shares are 39.6% for the independent-pair scale and 60.4% for the inter-pair ratio (Table S5a); the

AEM endpoint ratios in main Table 1 give about 37% and 63%. The first share combines a pair-change rate that falls (about 47% of the logarithmic decrease in KOH and 44% in the AEM) with a residence displacement that grows slightly (about $-7\%$ in both). Counted against raw transfers instead, the transfer rate accounts for only about 12% (KOH) and 5% (AEM) of the decrease, and $f_{\mathrm{eff}}$ for the rest. If the pair reference is separated further, the appropriate displacement mean is the rate-weighted $G_0^* = 6\overline{D}_{0,\mathrm{pair}}/\overline{\Gamma}_{\mathrm{pair}} = \sum_b \Gamma_{\mathrm{pair},b} G_{0,b} / \sum_b \Gamma_{\mathrm{pair},b}$. These are central shares of a measured decomposition, without separate confidence intervals, and not causal percentages. Table S5c reports AEM endpoint ratios using $\lambda = 20$ rather than 50 as the water-rich reference.

## Diffusion fits and closure

All components are fitted with the same origins, lags and weights (main-text Methods). For the anisotropic AEM channel, scalar coefficients are one-third of the trace of the corresponding diffusion tensor. Primary diffusion fits use time origins spaced by 20 saved frames (0.1 ps) and lag points of 10, 15, 20, 30, 40, 50, 70 and 100 ps; KOH fits over 100–500 ps retain the concentration trend (Fig. S9a,b). The pointwise logarithmic slope

$$\alpha_\nu(\tau) = \frac{\mathrm{d} \ln M_\nu(\tau)}{\mathrm{d} \ln \tau} \tag{S23}$$

equals one for diffusive growth. At 17.89 M, total slopes are approximately 0.535, 0.809 and 0.967 at 10, 100 and 500 ps, and structural slopes 0.642, 0.890 and 0.997 (Fig. S9c,d).

Across the twelve condition means, maximum residuals are below $2 \times 10^{-9}\ \text{Å}^2\,\mathrm{ps}^{-1}$ for the diffusion-component sum and at machine precision (below $3 \times 10^{-16}$) for the ratio-of-means factorization and the pathway-probability normalization.

## Checks summarized in the main text

Each check below changes one analysis choice and asks whether the main trends survive.

*Few hydroxide ions in dilute KOH.* The 0.56 and 1.13 M cells contain one and two hydroxide ions, so their statistics come from one or two defect trajectories. Their correlation factors, 0.0615 and 0.0595, agree within 4% with the value of 0.0601 at 2.32 M, where four hydroxide ions are present (Table S4b). The water-rich KOH value is therefore not an artifact of following a single ion.

*Matched reference.* Recomputing the reference from only the transfers inside the fitted windows changes it by less than 0.4% for all twelve conditions (Note 2; Table S4b). This check does not test whether hydroxide ions that stay in water behave differently from those that leave it: AEM transport is always conditional on stays in water (Note 1).

*Fitting window.* Between 0.56 and 17.89 M KOH, fits over 100–500 ps give 14.0-fold and 8.3-fold decreases in $D_{\mathrm{tot}}$ and $D_{\mathrm{str}}$, compared with 14.3 and 9.6 for the primary 10–100 ps window, and the share of the structural decrease carried by the inter-pair factor changes from 60.4% to 57.6% (Table S5a; Fig. S9a,b). Because the mean squares at 17.89 M are not yet fully linear (local slopes in the previous subsection), the trends are robust but exact magnitudes depend on the window.

*Choice of water-rich AEM reference.* The condition $\lambda = 50$ has only five complete blocks and the largest initial proton deficit (Table S1b). With $\lambda = 20$ as the water-rich reference instead, the rich-to-poor ratios are 4.07 for $D_{\mathrm{str}}$, 2.19 for $\Gamma_{\mathrm{pair}}$, 2.07 for $f_{\mathrm{inter}}$ and 3.45 for $f_{\mathrm{eff}}$, compared with 6.85, 2.33, 3.38 and 6.30 for $\lambda = 50$ (Table S5c). The decreases are smaller because $\lambda = 20$ is already drier, but every quantity changes in the same direction.

*Short residences.* Longer residences could in principle raise the return probability by themselves. Excluding short KOH residences, or comparing only residences of similar relative lifetime, leaves the

increase of return with concentration in place (Fig. S4b,c), so it is not a consequence of longer residences alone.

*Residence sums and the fitted cross coefficient.* Summed through $K = 30$, the residence covariances give $-0.003$ and $-0.019$ $Å^2\,ps^{-1}$ at the KOH endpoints and $+0.013$ and $-0.060$ $Å^2\,ps^{-1}$ at the AEM endpoints, compared with fitted cross coefficients of $-0.007$, $-0.021$, $+0.013$ and $-0.057$ $Å^2\,ps^{-1}$ (Fig. S7; Note 5). They agree within the fit uncertainty at the water-rich endpoints ($\pm 0.015$ and $\pm 0.020$) and within 10% at the water-poor endpoints.

# Supplementary tables

Table S1: **Simulation compositions and sampling.** Durations are analyzed trajectory spans; $n_{\text{blk}}$ counts complete 1 ns blocks. In KOH, the number of formula units equals the number of hydroxide defects. In AEM, $N_{\text{O,aq}} = 8\lambda$ counts water and hydroxide oxygen sites, $n_{\text{mem}}(0)$ is the initial non-aqueous proton deficit and $\overline{n}_{\text{mem}}$ its time average; the mean aqueous defect count is $8 - \overline{n}_{\text{mem}}$ (Note 1).

**a. Aqueous KOH at 333 K**

| $c$ (M) | KOH units | Waters | Duration (ns) | $n_{\text{blk}}$ |
| ---: | ---: | ---: | ---: | ---: |
| 0.56 | 1 | 98 | 10.148 | 10 |
| 1.13 | 2 | 96 | 7.261 | 7 |
| 2.32 | 4 | 92 | 8.421 | 8 |
| 6.26 | 10 | 80 | 10.216 | 10 |
| 12.25 | 18 | 64 | 10.218 | 10 |
| 17.89 | 25 | 50 | 10.217 | 10 |

**b. AEM at 350 K**

| $\lambda$ | $N_{\text{O,aq}}$ | Atoms | Duration (ns) | $n_{\text{blk}}$ | $n_{\text{mem}}(0)$ | $\overline{n}_{\text{mem}}$ |
| ---: | ---: | ---: | ---: | ---: | ---: | ---: |
| 50 | 400 | 1676 | 5.164 | 5 | 3 | 3.048 |
| 20 | 160 | 956 | 15.140 | 15 | 1 | 1.639 |
| 15 | 120 | 836 | 15.561 | 15 | 0 | 0.014 |
| 12 | 96 | 764 | 25.844 | 25 | 1 | 1.001 |
| 10 | 80 | 716 | 21.815 | 20 | 1 | 1.000 |
| 5 | 40 | 596 | 22.345 | 22 | 2 | 2.114 |

Table S2: **Uncertainty in water-rich to water-poor endpoint comparisons.** Endpoints are 0.56 and 17.89 M KOH and $\lambda = 50$ and 5 in AEM; all fits use 10–100 ps. Entries are estimates [95% intervals]. Fold decreases are ratios of rich to poor condition means; percentage decreases are $100(1 - \overline{z}_{\text{poor}}/\overline{z}_{\text{rich}})$. Estimators are those of Tables S3 and S4.

| Quantity | KOH | AEM |
| :--- | ---: | ---: |
| $D_{\text{tot}}$ decrease (fold) | 14.31 [11.12, 18.42] | 14.75 [12.89, 17.01] |
| $D_{\text{str}}$ decrease (fold) | 9.60 [7.57, 12.17] | 6.85 [6.25, 7.56] |
| $\Gamma_{\text{raw}}$ decrease (%) | 24.2 [21.1, 27.2] | 8.5 [5.7, 11.1] |
| $f_{\text{eff}}$ decrease (%) | 86.1 [82.8, 88.8] | 84.1 [82.8, 85.4] |
| $\Gamma_{\text{pair}}$ decrease (fold) | 2.87 [2.77, 2.98] | 2.33 [2.21, 2.43] |

KOH intervals use the log-delta Student-$t$ approximation with Welch degrees of freedom (ten blocks per endpoint); AEM intervals use 100,000 joint block-bootstrap resamples (five rich and 22 poor blocks). Procedures are given in Note 6. Matched-window check (Note 2), same bootstrap method: $f_{\text{match}}$ decreases by 86.1% [83.6, 88.4] in KOH and 84.1% [82.8, 85.4] in AEM; the corresponding KOH intervals for $D_{\text{tot}}$ and $D_{\text{str}}$ are [11.53, 17.88] and [7.95, 11.79], and the AEM intervals are unchanged.

Table S3: **Diffusion coefficients for all conditions.** Means ± one block standard error, in $\text{Å}^2\,\text{ps}^{-1}$, from 10–100 ps fits using identical origins and lags, so that $D_{\text{tot}} = D_{\text{str}} + D_{\text{veh}} + D_{\text{cross}}$. $w$ is the nominal loading: water/K in KOH and aqueous oxygen/fixed cation in AEM. AEM coefficients are conditional on continuously aqueous intervals.

| Condition | $w$ | $n_{\text{blk}}$ | $D_{\text{tot}}$ | $D_{\text{str}}$ | $D_{\text{veh}}$ | $D_{\text{cross}}$ |
|:---|---:|---:|---:|---:|---:|---:|
| KOH 0.56 M | 98 | 10 | $0.340 \pm 0.033$ | $0.282 \pm 0.028$ | $0.0655 \pm 0.0046$ | $-0.007 \pm 0.015$ |
| KOH 1.13 M | 48 | 7 | $0.341 \pm 0.015$ | $0.262 \pm 0.023$ | $0.0795 \pm 0.0035$ | $-0.001 \pm 0.018$ |
| KOH 2.32 M | 23 | 8 | $0.300 \pm 0.015$ | $0.237 \pm 0.012$ | $0.0641 \pm 0.0024$ | $-0.0017 \pm 0.0094$ |
| KOH 6.26 M | 8 | 10 | $0.1655 \pm 0.0061$ | $0.1278 \pm 0.0039$ | $0.0515 \pm 0.0006$ | $-0.0138 \pm 0.0035$ |
| KOH 12.25 M | 3.56 | 10 | $0.0594 \pm 0.0033$ | $0.0525 \pm 0.0029$ | $0.0272 \pm 0.0008$ | $-0.0203 \pm 0.0007$ |
| KOH 17.89 M | 2 | 10 | $0.0238 \pm 0.0017$ | $0.0294 \pm 0.0012$ | $0.0151 \pm 0.0003$ | $-0.0207 \pm 0.0008$ |
| AEM $\lambda = 50$ | 50 | 5 | $0.447 \pm 0.017$ | $0.331 \pm 0.010$ | $0.1031 \pm 0.0030$ | $0.013 \pm 0.020$ |
| AEM $\lambda = 20$ | 20 | 15 | $0.2010 \pm 0.0069$ | $0.1967 \pm 0.0037$ | $0.0705 \pm 0.0016$ | $-0.0662 \pm 0.0059$ |
| AEM $\lambda = 15$ | 15 | 15 | $0.1104 \pm 0.0045$ | $0.1246 \pm 0.0030$ | $0.0589 \pm 0.0011$ | $-0.0731 \pm 0.0030$ |
| AEM $\lambda = 12$ | 12 | 25 | $0.1148 \pm 0.0035$ | $0.1215 \pm 0.0028$ | $0.0581 \pm 0.0011$ | $-0.0648 \pm 0.0023$ |
| AEM $\lambda = 10$ | 10 | 20 | $0.0927 \pm 0.0028$ | $0.1024 \pm 0.0033$ | $0.0552 \pm 0.0012$ | $-0.0649 \pm 0.0022$ |
| AEM $\lambda = 5$ | 5 | 22 | $0.0303 \pm 0.0019$ | $0.0484 \pm 0.0020$ | $0.0394 \pm 0.0013$ | $-0.0574 \pm 0.0018$ |

Table S4: **Exchange activity, correlation factors and residence statistics.** Means ± one block standard error unless stated. Rates are numbers of events per hydroxide per picosecond spent in water ($ps^{-1}$); $C_0 = \langle|\mathbf{d}|^2\rangle$ and $G_0 = \langle|\mathbf{g}|^2\rangle$ are in $Å^2$. Dimensionless factors are evaluated within each block before averaging, so their separate means need not multiply (Note 6). $f_{\text{match}}$ and $\rho_{\text{ref}} = D_{0,\text{match}}/D_{0,\text{raw}}$ are the matched-window check of Note 2. In panel c, $N_{\text{raw}}$ is the mean number of recorded transfers per complete residence, $N_{\text{eff}} = G_0/C_0$ and $\langle\Delta t\rangle$ is the mean residence duration; on matched intervals $f_{\text{intra}} = N_{\text{eff}}/N_{\text{raw}}$ (Note 2). Panel c lists the endpoints; main Fig. 3 shows $\Gamma_{\text{pair}}$ and $G_0$ (normalized) and $N_{\text{raw}}$ and $N_{\text{eff}}$ for all conditions.

**a. Exchange activity**

| Condition | $\Gamma_{\text{raw}}$ | $C_0$ | Condition | $\Gamma_{\text{raw}}$ | $C_0$ |
|---|---|---|---|---|---|
| KOH 0.56 M | 4.527 ± 0.077 | 6.052 ± 0.002 | AEM $\lambda = 50$ | 4.888 ± 0.046 | 6.055 ± 0.002 |
| KOH 1.13 M | 4.350 ± 0.044 | 6.067 ± 0.001 | AEM $\lambda = 20$ | 5.295 ± 0.037 | 6.063 ± 0.001 |
| KOH 2.32 M | 3.906 ± 0.037 | 6.066 ± 0.002 | AEM $\lambda = 15$ | 5.453 ± 0.035 | 6.062 ± 0.001 |
| KOH 6.26 M | 3.187 ± 0.014 | 6.049 ± 0.002 | AEM $\lambda = 12$ | 5.036 ± 0.025 | 6.066 ± 0.001 |
| KOH 12.25 M | 3.201 ± 0.039 | 6.012 ± 0.001 | AEM $\lambda = 10$ | 4.904 ± 0.031 | 6.069 ± 0.001 |
| KOH 17.89 M | 3.433 ± 0.026 | 6.005 ± 0.001 | AEM $\lambda = 5$ | 4.472 ± 0.058 | 6.076 ± 0.001 |

**b. Correlation factors and matched-window reference**

| Condition | $f_{\text{eff}}$ | $f_{\text{intra}}$ | $f_{\text{inter}}$ | $f_{\text{match}}$ | $\rho_{\text{ref}}$ |
|---|---|---|---|---|---|
| KOH 0.56 M | 0.0615 ± 0.0055 | 0.4291 ± 0.0074 | 0.144 ± 0.014 | 0.0613 ± 0.0053 | 1.001 ± 0.006 |
| KOH 1.13 M | 0.0595 ± 0.0051 | 0.4202 ± 0.0032 | 0.142 ± 0.013 | 0.0592 ± 0.0050 | 1.003 ± 0.004 |
| KOH 2.32 M | 0.0601 ± 0.0031 | 0.4042 ± 0.0040 | 0.1492 ± 0.0087 | 0.0603 ± 0.0032 | 0.998 ± 0.003 |
| KOH 6.26 M | 0.0397 ± 0.0011 | 0.3634 ± 0.0017 | 0.1094 ± 0.0033 | 0.0398 ± 0.0011 | 0.999 ± 0.002 |
| KOH 12.25 M | 0.01633 ± 0.00075 | 0.2831 ± 0.0020 | 0.0576 ± 0.0024 | 0.0163 ± 0.0007 | 0.999 ± 0.003 |
| KOH 17.89 M | 0.00855 ± 0.00032 | 0.2326 ± 0.0028 | 0.0368 ± 0.0015 | 0.00852 ± 0.00031 | 1.003 ± 0.003 |
| AEM $\lambda = 50$ | 0.0671 ± 0.0016 | 0.4544 ± 0.0038 | 0.1478 ± 0.0045 | 0.0672 ± 0.0017 | 0.998 ± 0.003 |
| AEM $\lambda = 20$ | 0.03678 ± 0.00069 | 0.4061 ± 0.0017 | 0.0906 ± 0.0019 | 0.0368 ± 0.0007 | 0.999 ± 0.002 |
| AEM $\lambda = 15$ | 0.02263 ± 0.00059 | 0.3676 ± 0.0014 | 0.0616 ± 0.0017 | 0.0226 ± 0.0006 | 1.001 ± 0.002 |
| AEM $\lambda = 12$ | 0.02388 ± 0.00057 | 0.3654 ± 0.0017 | 0.0653 ± 0.0014 | 0.0239 ± 0.0006 | 1.000 ± 0.001 |
| AEM $\lambda = 10$ | 0.02063 ± 0.00062 | 0.3399 ± 0.0018 | 0.0607 ± 0.0019 | 0.0206 ± 0.0006 | 1.001 ± 0.002 |
| AEM $\lambda = 5$ | 0.01066 ± 0.00039 | 0.2438 ± 0.0041 | 0.0438 ± 0.0015 | 0.0107 ± 0.0004 | 0.999 ± 0.003 |

**c. Residence statistics at the endpoints (central block estimates)**

| Condition | $\Gamma_{\text{pair}}$ ($ps^{-1}$) | $G_0$ ($Å^2$) | $N_{\text{raw}}$ | $N_{\text{eff}}$ | $\langle\Delta t\rangle$ (ps) |
|---|---|---|---|---|---|
| KOH 0.56 M | 0.970 | 12.1 | 4.67 | 2.00 | 1.03 |
| KOH 17.89 M | 0.338 | 14.2 | 10.12 | 2.36 | 2.93 |
| AEM $\lambda = 50$ | 1.155 | 11.6 | 4.23 | 1.92 | 0.86 |
| AEM $\lambda = 5$ | 0.497 | 13.4 | 9.02 | 2.20 | 2.02 |

Table S5: **Sensitivity to fitting window, block grouping and reference hydration.** **a**, KOH ratios between 0.56 and 17.89 M, with logarithmic shares from Eq. S22; the independent-pair share combines pair-change rate and squared residence displacement. **b**, AEM reblocking: existing 1 ns estimates are averaged in longer groups (no refitting); entries are means ± one standard error across groups, in $\text{Å}^2\,\text{ps}^{-1}$. “Blocks used” gives the number of 1 ns blocks included; a dash marks a single group, for which no uncertainty can be estimated. **c**, AEM rich-to-poor ratios using two water-rich references, from unrounded block means and the exposure-based factors of Table S4.

**a. KOH fitting-window comparison**

| Window (ps) | $D_{\text{str}}^{\text{rich}}/D_{\text{str}}^{\text{poor}}$ | Independent-pair share (%) | Inter-pair share (%) |
|---|---:|---:|---:|
| 10–100 | 9.60 | 39.6 | 60.4 |
| 100–500 | 8.25 | 42.4 | 57.6 |

**b. AEM block grouping**

| $\lambda$ | Group length (ns) | Groups | Blocks used | $D_{\text{tot}}$ | $D_{\text{cross}}$ |
|---:|---:|---:|---:|---:|---:|
| 50 | 1 | 5 | 5/5 | $0.447 \pm 0.017$ | $0.013 \pm 0.020$ |
| 50 | 2 | 2 | 4/5 | $0.442 \pm 0.018$ | $0.004 \pm 0.022$ |
| 50 | 5 | 1 | 5/5 | 0.4473 (—) | 0.0130 (—) |
| 5 | 1 | 22 | 22/22 | $0.0303 \pm 0.0019$ | $-0.0574 \pm 0.0018$ |
| 5 | 2 | 11 | 22/22 | $0.0303 \pm 0.0022$ | $-0.0574 \pm 0.0016$ |
| 5 | 5 | 4 | 20/22 | $0.0287 \pm 0.0020$ | $-0.0570 \pm 0.0013$ |

**c. Choice of water-rich AEM reference**

| Quantity | $\lambda = 50$ / $\lambda = 5$ | $\lambda = 20$ / $\lambda = 5$ |
|---|---:|---:|
| $D_{\text{tot}}$ | 14.7 | 6.63 |
| $D_{\text{str}}$ | 6.85 | 4.07 |
| $\Gamma_{\text{pair}}$ | 2.33 | 2.19 |
| $f_{\text{inter}}$ | 3.38 | 2.07 |
| $f_{\text{eff}}$ | 6.30 | 3.45 |

Table S6: **Exact return, the uniform-choice reference and local water connections.** Block means ± one standard error; coverage is reported without an error bar. **a**, $P_{\text{obs}}$ is measured exact return; $P_{\text{ref}}$ is uniform selection among eligible water donors with the observed exit side retained; $\Delta P = P_{\text{obs}} - P_{\text{ref}}$ is formed within each block; coverage is the fraction of classified exits whose observed destination belongs to the eligible candidate set. **b**, $p_{0,A}$ is the fraction of pair entries with no alternative water donor to $A$, excluding the current pair and $X$. Class $s$ contains entries where $B$ accepts exactly three hydrogen bonds from neutral water and donates at least one to neutral water; $P_{\text{exact}|s}$ is exact return within this class and $R_{1,s}$ the adjacent signed ratio of Eq. S12. Definitions are given in Note 4.

**a. Observed return and the uniform-choice reference**

| Condition | $n_{\text{blk}}$ | $P_{\text{obs}}$ | $P_{\text{ref}}$ | $\Delta P$ | Coverage |
| --- | ---: | ---: | ---: | ---: | ---: |
| KOH 0.56 M | 10 | $0.326 \pm 0.005$ | $0.232 \pm 0.002$ | $0.094 \pm 0.004$ | 0.9985 |
| KOH 1.13 M | 7 | $0.318 \pm 0.003$ | $0.231 \pm 0.002$ | $0.087 \pm 0.002$ | 0.9986 |
| KOH 2.32 M | 8 | $0.329 \pm 0.004$ | $0.228 \pm 0.001$ | $0.101 \pm 0.003$ | 0.9981 |
| KOH 6.26 M | 10 | $0.373 \pm 0.002$ | $0.249 \pm 0.001$ | $0.124 \pm 0.002$ | 0.9983 |
| KOH 12.25 M | 10 | $0.497 \pm 0.004$ | $0.352 \pm 0.002$ | $0.144 \pm 0.003$ | 0.9981 |
| KOH 17.89 M | 10 | $0.646 \pm 0.003$ | $0.529 \pm 0.003$ | $0.117 \pm 0.003$ | 0.9983 |
| AEM $\lambda = 50$ | 5 | $0.303 \pm 0.004$ | $0.225 \pm 0.003$ | $0.079 \pm 0.002$ | 0.9972 |
| AEM $\lambda = 20$ | 15 | $0.382 \pm 0.002$ | $0.263 \pm 0.001$ | $0.119 \pm 0.001$ | 0.9968 |
| AEM $\lambda = 15$ | 15 | $0.445 \pm 0.002$ | $0.296 \pm 0.001$ | $0.149 \pm 0.001$ | 0.9972 |
| AEM $\lambda = 12$ | 25 | $0.429 \pm 0.002$ | $0.286 \pm 0.001$ | $0.143 \pm 0.001$ | 0.9972 |
| AEM $\lambda = 10$ | 20 | $0.453 \pm 0.002$ | $0.302 \pm 0.001$ | $0.151 \pm 0.001$ | 0.9973 |
| AEM $\lambda = 5$ | 22 | $0.561 \pm 0.006$ | $0.386 \pm 0.005$ | $0.175 \pm 0.003$ | 0.9971 |

**b. Entry connectivity and return within a coordination class**

| Condition | $p_{0,A}$ | $P_{\text{exact}\vert s}$ | $R_{1,s}$ |
| --- | ---: | ---: | ---: |
| KOH 0.56 M | $0.0024 \pm 0.0008$ | $0.351 \pm 0.008$ | $-0.452 \pm 0.010$ |
| KOH 1.13 M | $0.0048 \pm 0.0008$ | $0.350 \pm 0.004$ | $-0.453 \pm 0.007$ |
| KOH 2.32 M | $0.0075 \pm 0.0009$ | $0.349 \pm 0.005$ | $-0.465 \pm 0.006$ |
| KOH 6.26 M | $0.0253 \pm 0.0011$ | $0.385 \pm 0.003$ | $-0.529 \pm 0.005$ |
| KOH 12.25 M | $0.1333 \pm 0.0026$ | $0.443 \pm 0.004$ | $-0.687 \pm 0.004$ |
| KOH 17.89 M | $0.4025 \pm 0.0074$ | $0.493 \pm 0.009$ | $-0.802 \pm 0.007$ |
| AEM $\lambda = 50$ | $0.0033 \pm 0.0002$ | $0.327 \pm 0.004$ | $-0.424 \pm 0.006$ |
| AEM $\lambda = 20$ | $0.0081 \pm 0.0004$ | $0.398 \pm 0.002$ | $-0.486 \pm 0.002$ |
| AEM $\lambda = 15$ | $0.0177 \pm 0.0006$ | $0.455 \pm 0.002$ | $-0.544 \pm 0.002$ |
| AEM $\lambda = 12$ | $0.0170 \pm 0.0005$ | $0.442 \pm 0.003$ | $-0.539 \pm 0.003$ |
| AEM $\lambda = 10$ | $0.0244 \pm 0.0009$ | $0.469 \pm 0.003$ | $-0.567 \pm 0.003$ |
| AEM $\lambda = 5$ | $0.1239 \pm 0.0089$ | $0.539 \pm 0.006$ | $-0.680 \pm 0.006$ |

Table S7: **Structural–vehicular covariance at the endpoints.** Entries in $\text{Å}^2\,\text{ps}^{-1}$; $n_{\text{blk}}$ in parentheses. **a**, Central block estimates of the same-residence contribution $\Gamma_{\text{ret}} H_0/3$ and delayed contribution $\Gamma_{\text{ret}} \sum_{k=1}^{30} H_k/3$, retaining both time orders (Eqs. S14 and S15), compared with the fitted cross coefficient of Table S3; their block standard errors are shown in Fig. S6. **b**, Means $\pm$ one block standard error of the internal-exchange and exit-pathway contributions $D_{\text{cross},\beta}^{(30)}$ (Eq. S17); each includes same-residence and delayed terms, and the four sum to the finite estimate on the same classifiable sequences.

**a. Same-residence and delayed contributions**

| Condition ($n_{\text{blk}}$) | Same residence | Delayed ($K = 30$) | Fitted coefficient |
| --- | ---: | ---: | ---: |
| KOH 0.56 M (10) | 0.184 | $-0.187$ | $-0.007 \pm 0.015$ |
| KOH 17.89 M (10) | 0.030 | $-0.049$ | $-0.0207 \pm 0.0008$ |
| AEM $\lambda = 50$ (5) | 0.193 | $-0.180$ | $0.013 \pm 0.020$ |
| AEM $\lambda = 5$ (22) | 0.030 | $-0.090$ | $-0.0574 \pm 0.0018$ |

**b. Internal-exchange and exit-pathway contributions**

| Condition ($n_{\text{blk}}$) | Internal exchange | Onward | Branch-back | Exact return |
| --- | ---: | ---: | ---: | ---: |
| KOH 0.56 M (10) | $-0.030 \pm 0.012$ | $0.023 \pm 0.017$ | $-0.005 \pm 0.010$ | $0.008 \pm 0.011$ |
| KOH 17.89 M (10) | $-0.0190 \pm 0.0036$ | $0.0019 \pm 0.0011$ | $0.0019 \pm 0.0010$ | $-0.0038 \pm 0.0024$ |
| AEM $\lambda = 50$ (5) | $-0.018 \pm 0.016$ | $0.036 \pm 0.010$ | $0.0248 \pm 0.0098$ | $-0.0295 \pm 0.0096$ |
| AEM $\lambda = 5$ (22) | $-0.0334 \pm 0.0065$ | $-0.0055 \pm 0.0023$ | $-0.0070 \pm 0.0030$ | $-0.0142 \pm 0.0052$ |

# Supplementary figures

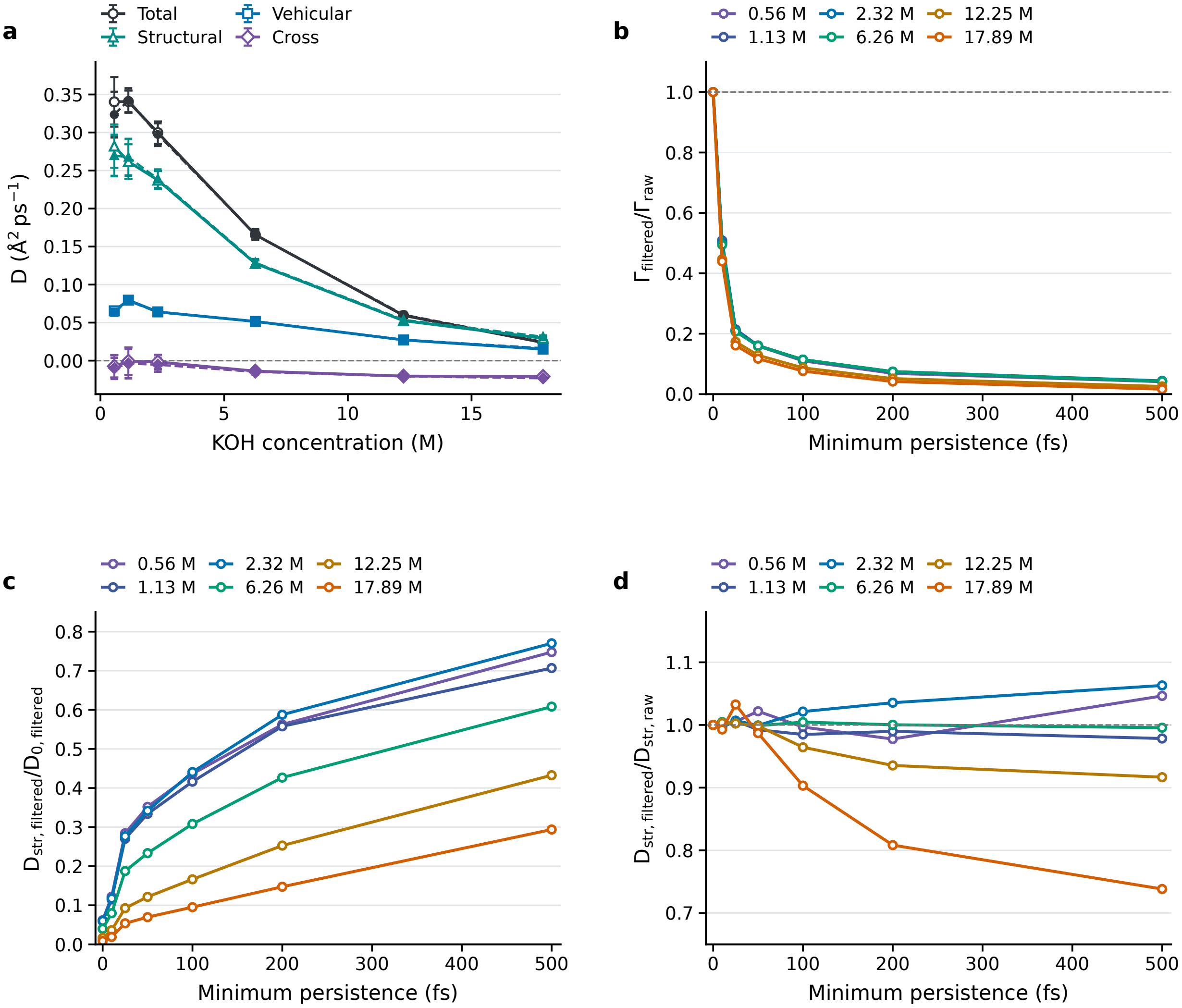


Figure S1: **Displacement preservation and persistence filtering in KOH.** **a**, Diffusion fits using the original defect coordinate (open symbols, solid lines) and complete pair boundaries (filled symbols, dashed lines); the two use different time origins, although their displacements agree exactly between matching boundaries. **b–d**, Transfer rate, correlation factor and structural diffusion as the minimum persistence time increases; rates and diffusion are normalized to their unfiltered values (Note 3). Error bars in a are block standard errors; b–d show central estimates.

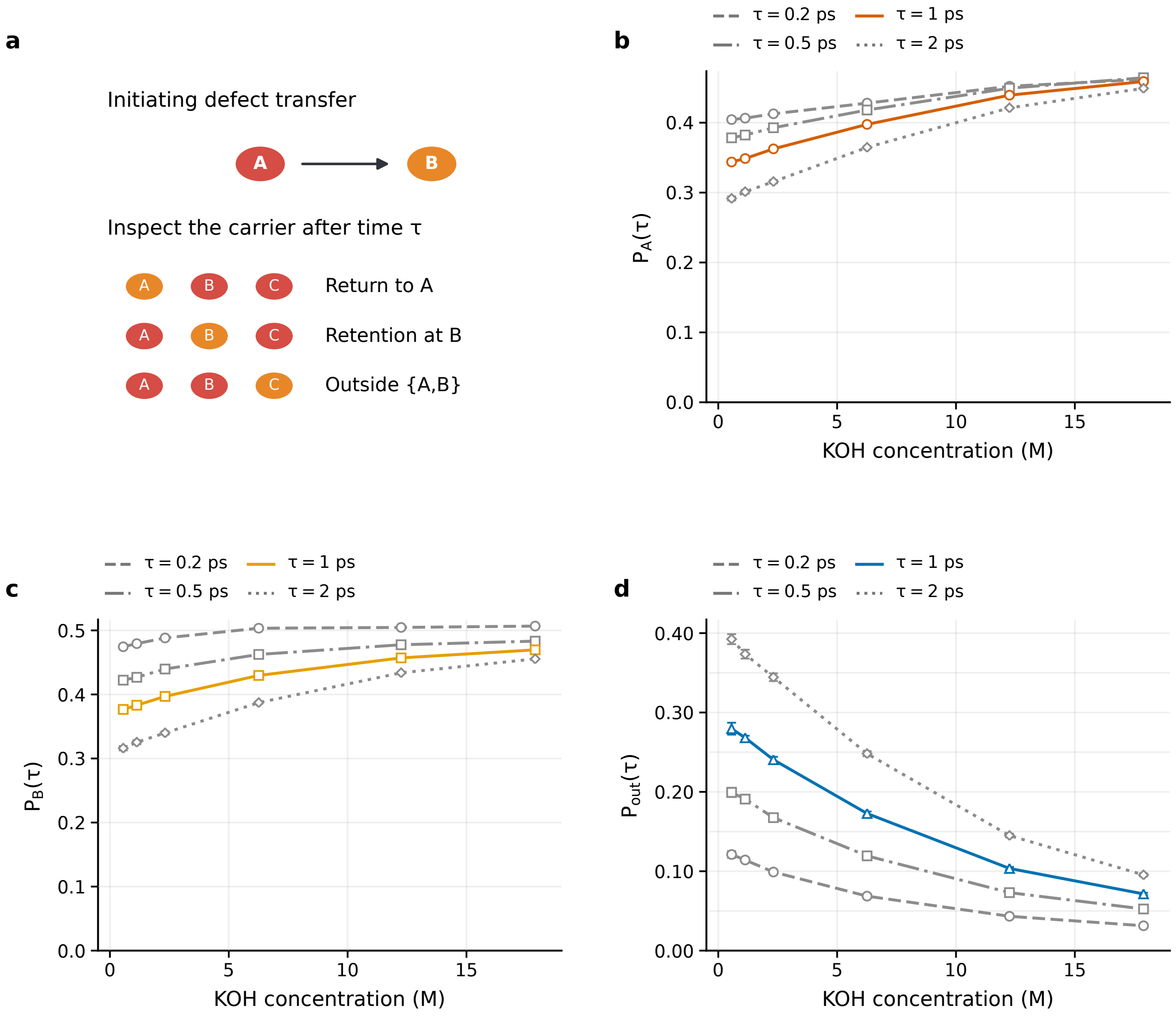


Figure S2: **Fixed-time endpoint classification in KOH.** **a**, After an initiating transfer $A \rightarrow B$, the carrier is inspected after a chosen time $\tau$; orange marks the carrier. Return to $A$, retention at $B$ and arrival outside $\{A, B\}$ are endpoint locations, not unique paths. **b–d**, Endpoint probabilities for six compositions at four observation times, with the 1 ps curves highlighted (Note 3).

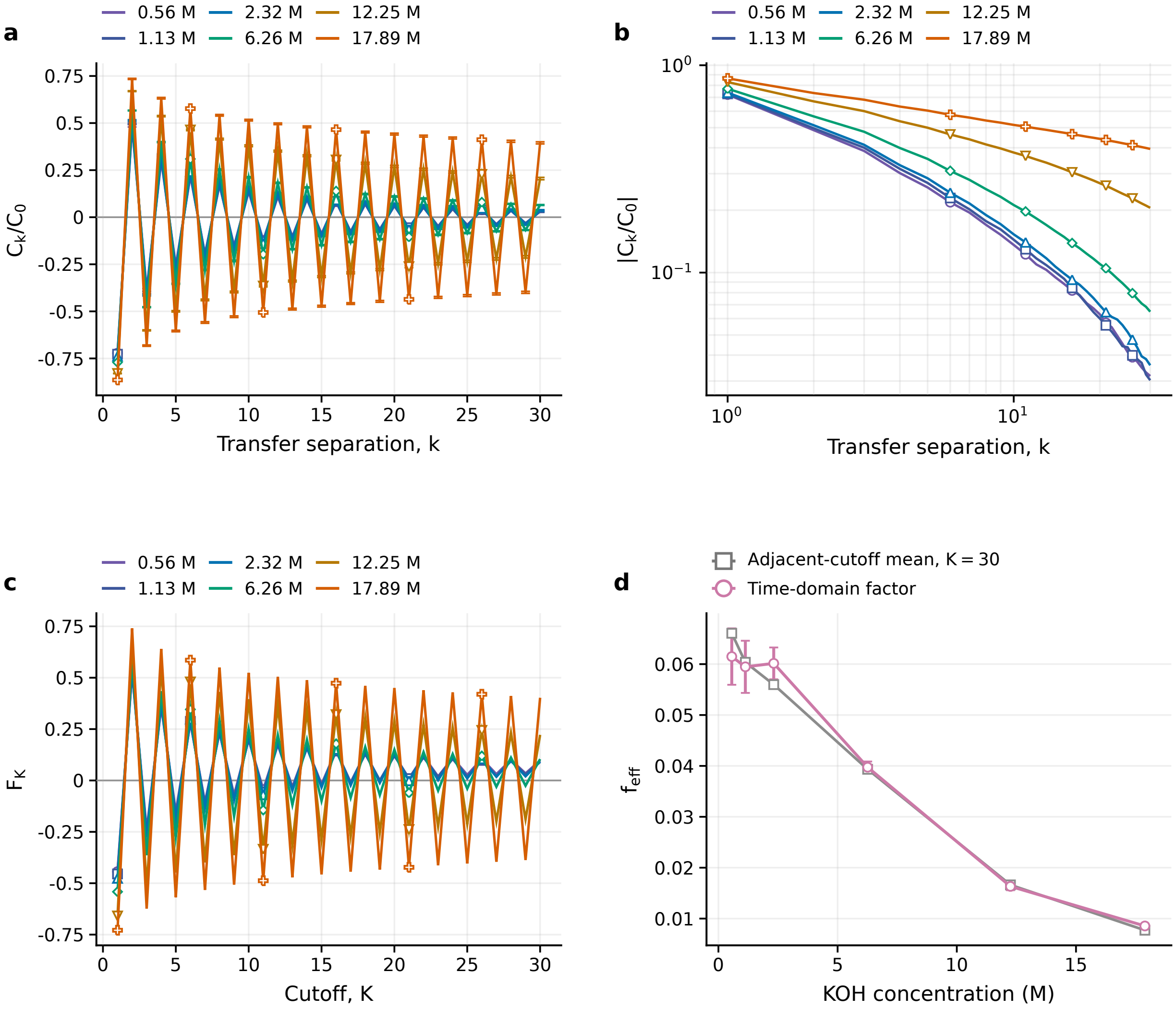


Figure S3: **Correlations in the raw transfer sequence.** **a**, Signed $C_k/C_0$, showing alternating reversal and reinforcement. **b**, Magnitude on logarithmic axes. **c**, Partial sums $F_K = 1 + 2\sum_{k=1}^{K} C_k/C_0$. **d**, Adjacent-cutoff mean $(F_{29} + F_{30})/2$ compared with $f_{\mathrm{eff}}$ from 10–100 ps fits. Transfer separation is not physical time (Note 3).

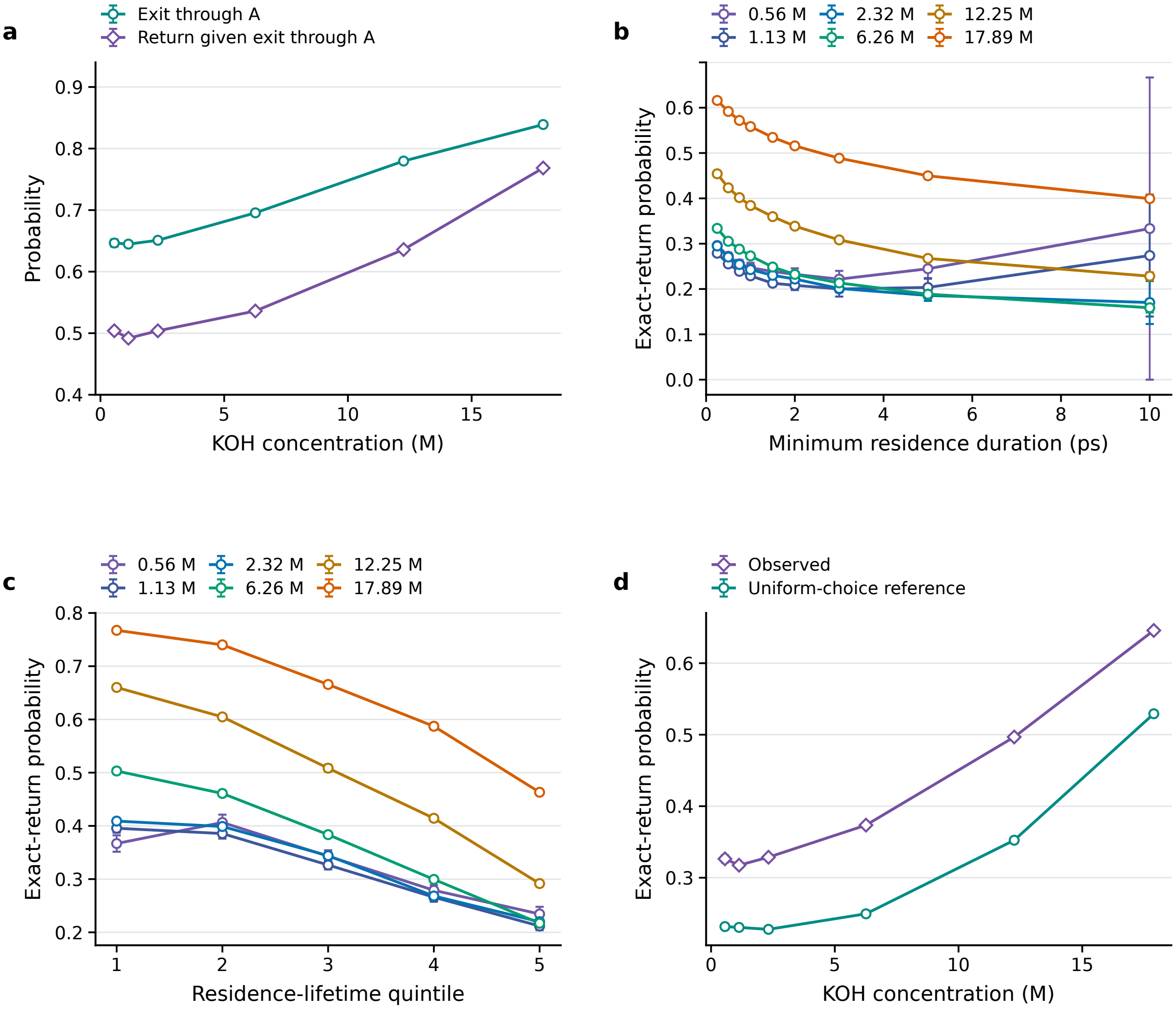


Figure S4: **KOH exact return and hydrogen-bond alternatives.** **a**, Probability of exit through the oxygen $A$ shared with the preceding pair, and probability of selecting the preceding oxygen given that exit side. **b**, Exact return after excluding residences shorter than each cutoff. **c**, Return within relative residence-lifetime quintiles. **d**, Observed return and uniform selection among eligible hydrogen-bonded waters on exits whose destination belongs to the candidate set (Note 4). Bars show block standard errors.

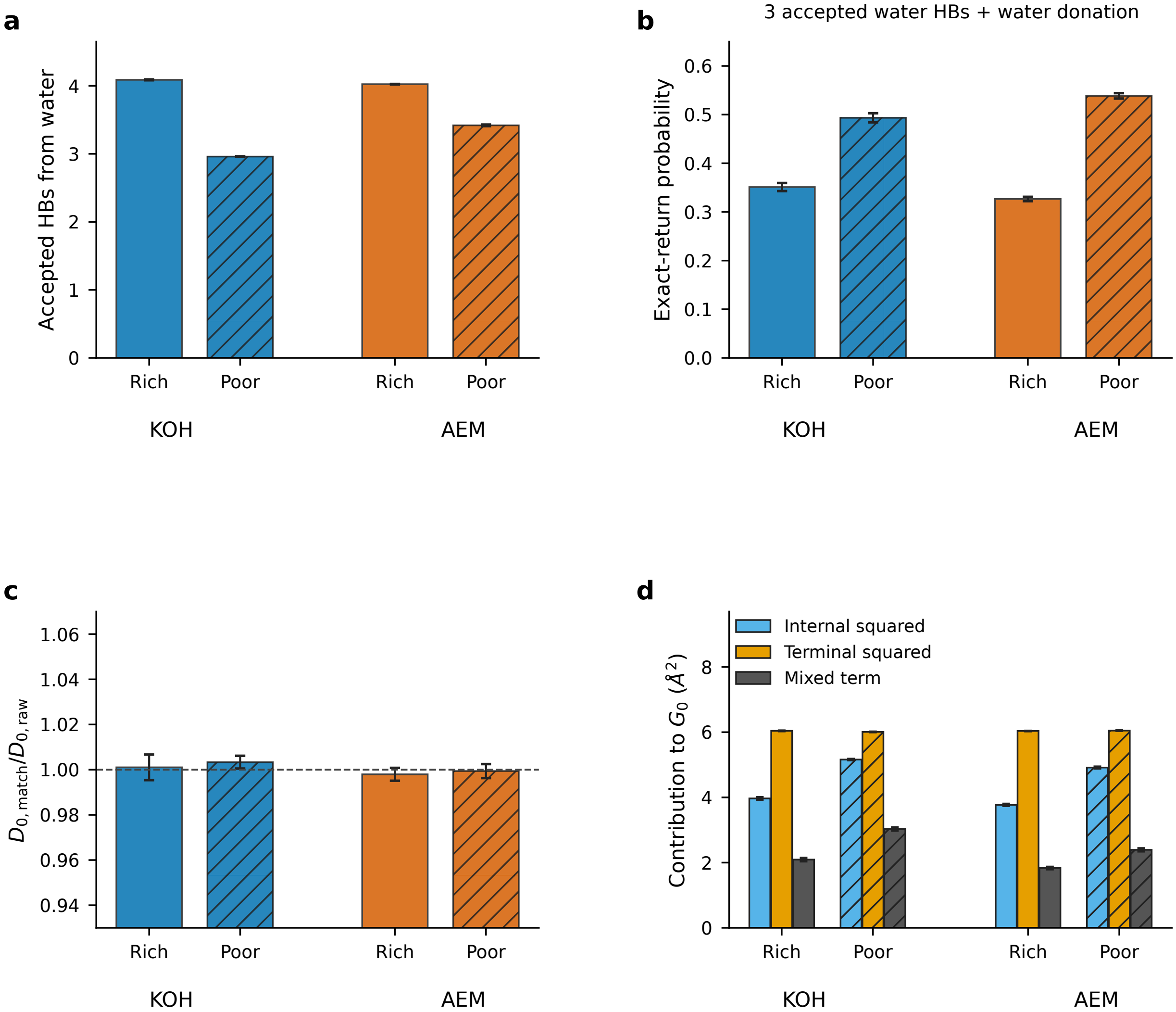


Figure S5: **Water coordination, matched reference and residence displacement scale.** Rich and poor denote the KOH and AEM endpoints of the main text. **a**, Equilibrium mean number of hydrogen bonds accepted from neutral water. **b**, Exact return within entry class $s$ (accepting three water hydrogen bonds and donating at least one to water). **c**, Ratio of matched-window to exposure-based references, $\rho_{\mathrm{ref}} = D_{0,\mathrm{match}}/D_{0,\mathrm{raw}}$ (Note 2; values in Table S4b). **d**, Contributions to $G_0$ from squared internal displacement, squared terminal transfer and twice their dot product (Eq. S13). Error bars are block standard errors. Water-only counts do not define a full solvation geometry.

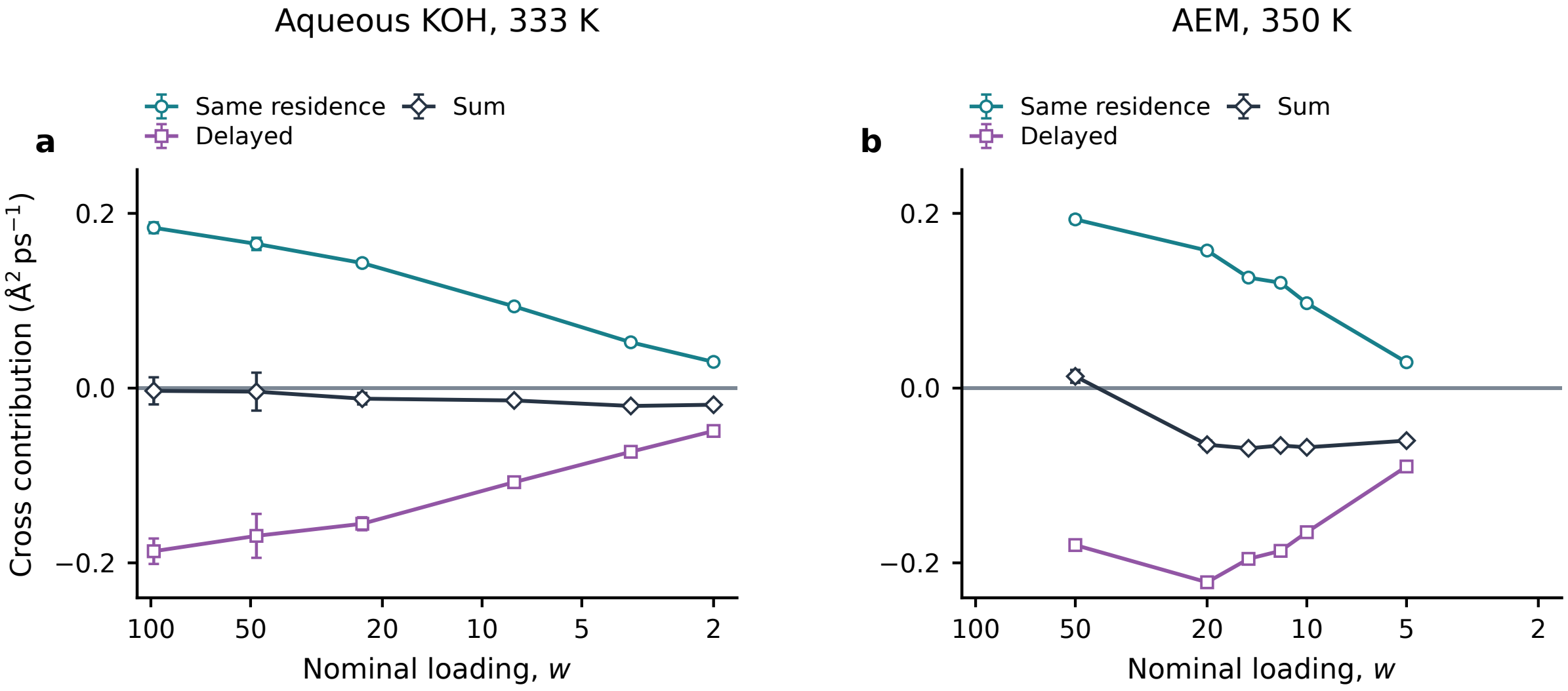


Figure S6: **Carrier translation reinforces structural motion within a residence but opposes it across residences.** **a**, Aqueous KOH at 333 K. **b**, AEM at 350 K. The same-residence contribution is $\Gamma_{\mathrm{ret}}H_0/3$; the delayed contribution is $\Gamma_{\mathrm{ret}}\sum_{k=1}^{30} H_k/3$, including both time orders (Eqs. S14 and S15); the third curve is their sum. Points and bars are block means and standard errors (Note 5).

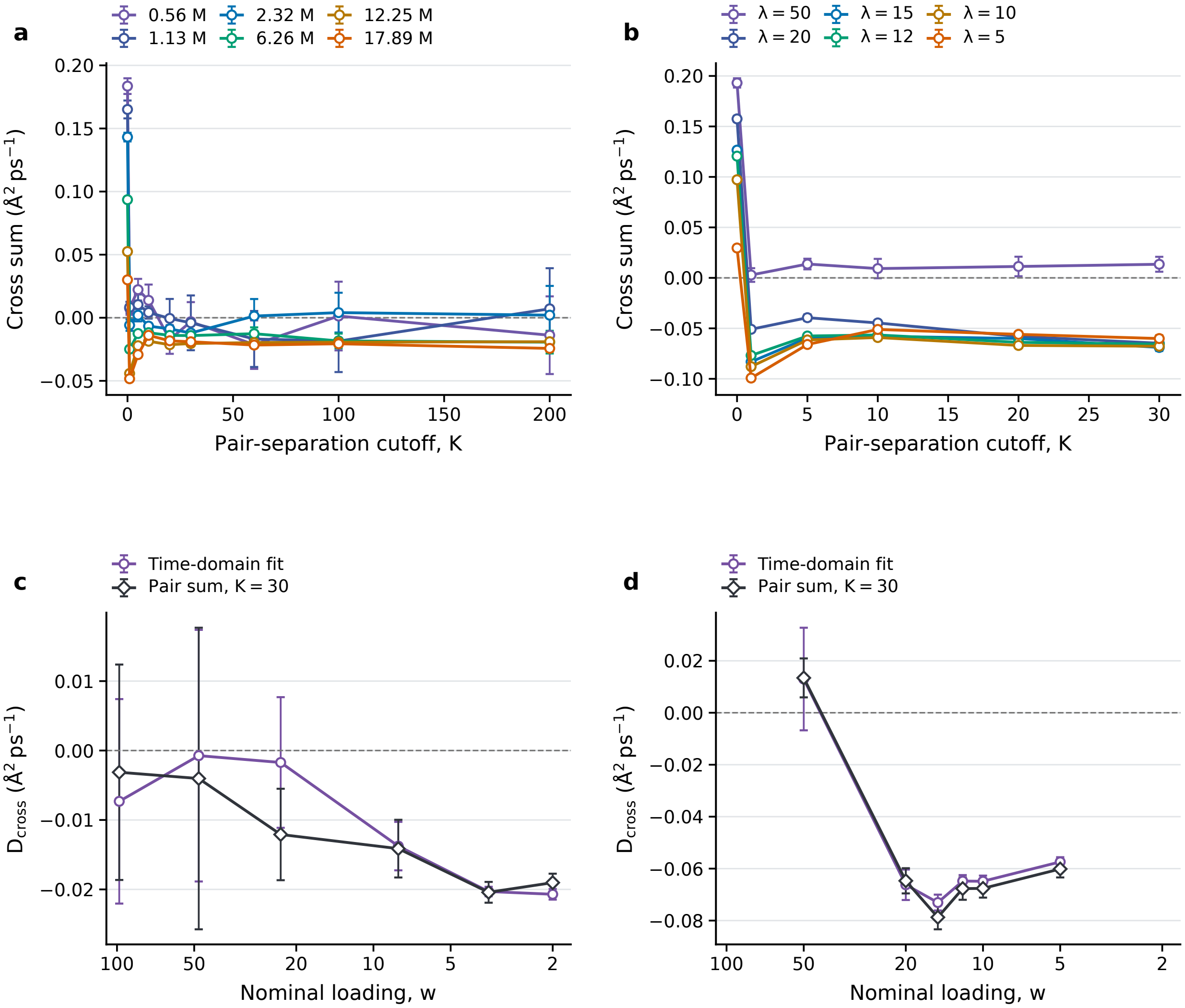


Figure S7: **Residence sums and fitted cross coefficients.** **a,b**, Cross sums through $K = 200$ in KOH at 333 K and $K = 30$ in the AEM at 350 K. **c,d**, Sums at $K = 30$ compared with the fitted cross coefficients (10–100 ps fits). Error bars are block standard errors. Loading $w$ is water/K in KOH and aqueous oxygen/fixed cation in the AEM (main-text Methods).

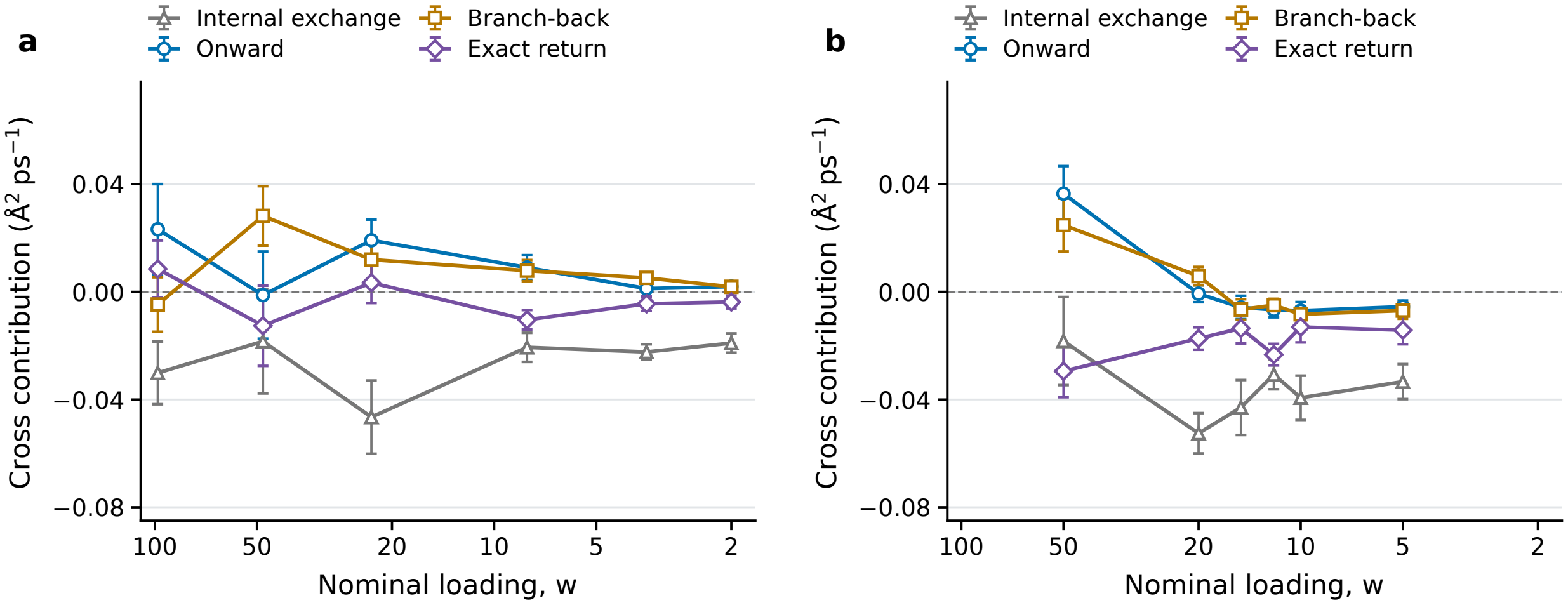


Figure S8: **Internal-exchange and exit-pathway contributions to structural–vehicular covariance.** **a**, KOH at 333 K. **b**, AEM at 350 K. Each contribution contains same-residence and delayed terms through $K = 30$, and the four sum to the finite cross estimate on the same classifiable sequences. Symbols and error bars are block means and standard errors; $w$ as in Fig. S7.

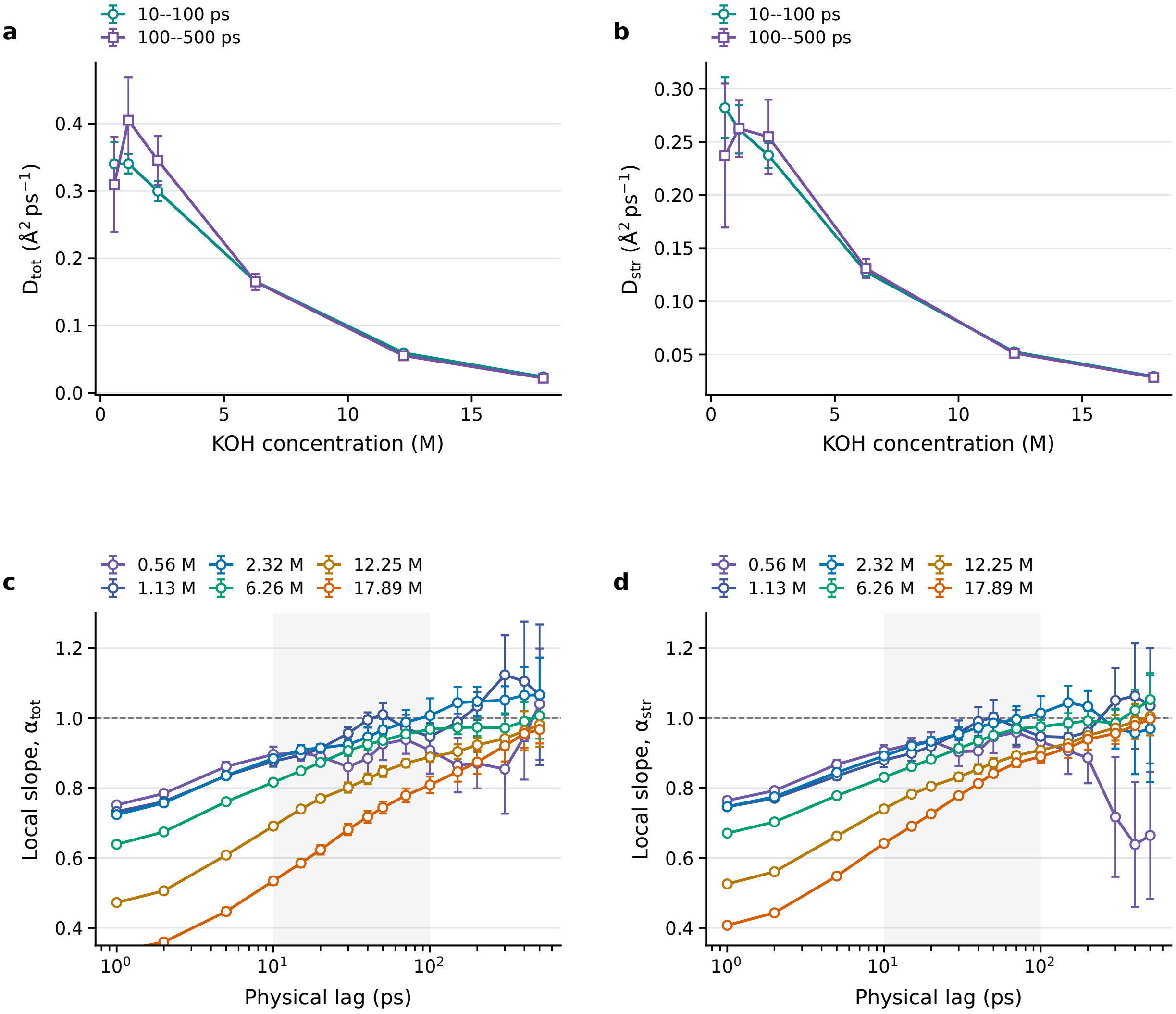


Figure S9: **Fitting-window checks in KOH.** **a,b**, Total and structural diffusion fitted over 10–100 and 100–500 ps for the same defect coordinate. **c,d**, Pointwise logarithmic slopes of the total and structural mean squares; shading marks 10–100 ps and the dashed line marks diffusive growth, $\alpha = 1$. Bars are block standard errors (Note 6).

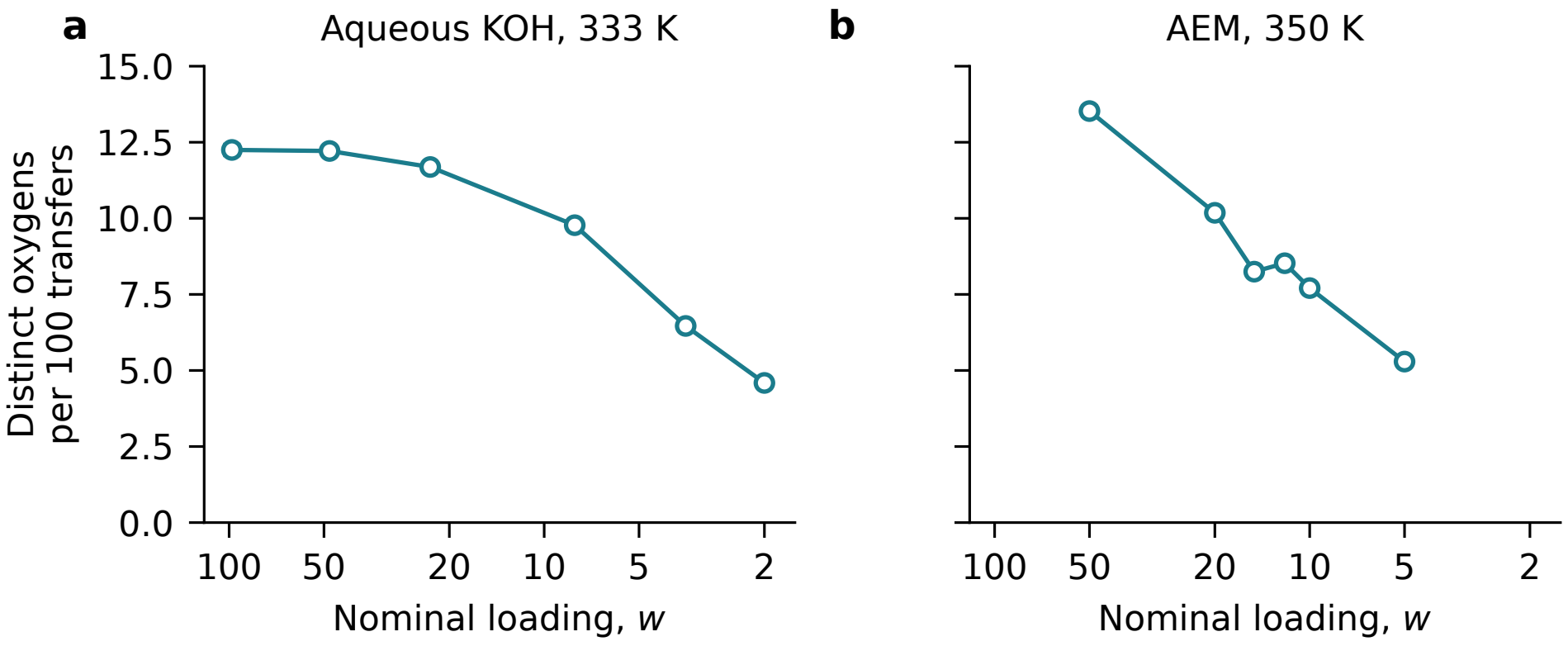


Figure S10: **Many transfers, few new oxygens.** Number of distinct oxygens visited in consecutive windows of 100 transfers of one hydroxide, versus nominal loading $w$, for **a**, aqueous KOH at 333 K and **b**, the AEM at 350 K. The starting oxygen of each window counts as visited. Windows lie inside one complete 1 ns block and, in the AEM, one continuously aqueous interval; all recorded transfers are included. Points are block means; block standard errors (0.03–0.16) are smaller than the symbols. The trend is the same for windows of 20, 50 and 200 transfers (Note 3).


\end{document}